\pdfoutput=1
\documentclass[journal,10pt,letterpaper]{IEEEtran}
\usepackage[letterpaper,margin=1in]{geometry}
\usepackage{amsmath,amssymb,amsthm,graphicx,booktabs,cite}
\usepackage[hidelinks]{hyperref}
\usepackage{capt-of}
\usepackage{placeins}
\newtheorem{theorem}{Theorem}
\newtheorem{lemma}{Lemma}
\newtheorem{corollary}{Corollary}
\newtheorem{proposition}{Proposition}
\newcommand{\E}{\mathbb E}
\newcommand{\Var}{\operatorname{Var}}
\begin{document}
\title{When Does One Shaped Grid Suffice? Rate Guarantees for Peak-Constrained Gaussian Channels}
\author{Gang~Liu, Guosheng~Xu, and~Guoai~Xu%
\thanks{(Corresponding author: Guosheng Xu.)}%
\thanks{Gang Liu and Guosheng Xu are with the School of Cyberspace Security, Beijing University of Posts and Telecommunications, Beijing 100876, China (e-mail: gang.liu@bupt.edu.cn; guoshengxu@bupt.edu.cn). Gang Liu is also with Trans-Asia Gas Pipeline Company Limited, Beijing, China.}%
\thanks{Guoai Xu is with the School of Computer Science and Technology, Harbin Institute of Technology, Shenzhen 518055, China (e-mail: xga@hit.edu.cn).}}
\maketitle
\begin{abstract}

Must a peak-limited transmitter switch grids when the best shaped constellation changes? At equal known normalized quadrature peaks from 1 to 6.4, 13 stored 64-QAM distributions are necessary and sufficient to stay within 0.002 bit per complex use of the best shaped QPSK, 16-QAM, or 64-QAM in symbol mutual information. With peak-SNR lookup errors up to \(0.02795\) dB, even arbitrary joint laws require 14 rows. A product table with axis magnitude probabilities in steps of 1/256 attains this minimum; it also attains the quantized minimum at known peaks. For bit-metric decoding, a labeled schedule stays within 0.02374 bit of a fixed library of 52 sign-symmetric product modes; switching among grids with optimized probabilities and axis labels can gain at most 0.02664 bit per complex use. At fixed rates of 2 and 2.5 bits per complex use the optimized-grid peak-SNR penalty is zero; at 3 it is positive for both receivers. A support-displacement bound explains local grid retention; under a circular peak constraint, ring shaping can reverse an APSK ranking. At net rate 2.5, retuning a rate-2/3 LDPC implementation lowered its observed 1\% block-error threshold by 0.90 dB, leaving 0.50 dB to the tested selector.

\end{abstract}
\section{Introduction}
\IEEEPARstart{A}{daptive} modulation commonly adds levels as peak signal-to-noise ratio (SNR) rises. If symbol probabilities can adapt, must the transmitter still switch grids to meet a rate target? A second question is when the best available alphabet falls short of capacity by more than a prescribed budget. Both decisions require rate comparisons over intervals, not just at isolated SNRs.

Under a scalar peak constraint the optimal input is discrete~\cite{smith}, but a change in its support~\cite{sharma} need not require switching grids. Ikeda et al.~\cite{ikeda} compared uniform QAM rates with capacity; earlier work studied multilevel coding on peak-limited channels~\cite{muller}. Probabilistic shaping adapts rates on a fixed grid~\cite{pas,ccdm}. B\"ocherer et al.~\cite{fixedqam} designed shaping codes under an average-power constraint and evaluated fixed 64-QAM. Buchali et al.~\cite{buchali} demonstrated rate adaptation with shaped 64-QAM and fixed forward error correction on an optical link. Xing et al.~\cite{xing} demonstrated rate adaptation on fixed 16-QAM in a peak-limited coherent optical access system. In numerical AWGN comparisons, Fehenberger et al.~\cite{fehenberger} found that two distributions per QAM format incurred at most a 0.1~dB SNR penalty relative to SNR-matched shaping over the ranges studied. In a separate study, Fehenberger et al.~\cite[Table~I]{mismatch64} tabulated four 64-QAM input distributions for a sensitivity penalty of at most 0.1~dB relative to SNR-matched shaping. Wiegart et al.~\cite{wiegart} evaluated shaped 4-PAM on peak-limited intensity-modulated links. Under separate quadrature peak limits, our benchmark is the best of three separately shaped grids at each amplitude. We determine how many 64-QAM distributions suffice to meet a symbol mutual information budget throughout the interval and prove that fewer cannot suffice.

For a complex envelope, geometry and power normalization also matter. Satellite APSK designs account for coding and amplifier characteristics~\cite{apskdesign}. Huleihel et al.~\cite{huleihel} gave sufficient constellation sizes for approximating a capacity-achieving radial input; their Lemma~1 bounds phase-quantization loss for nonoptimal amplitude distributions as well. Here we use the Pearson divergence to bound phase loss on specified rings for all relative ring rotations. These bounds let us certify when changing only the ring probabilities reverses the ordering of two finite constellations.

Xiao et al.~\cite{xiao} numerically constructed capacity-approaching inputs. Barletta and Dytso~\cite{evolution} proved that nonzero optimal support points are locally stable and that local changes in support size can occur only at the origin. Related work bounds support size~\cite{epsilon,count} and capacity~\cite{thangaraj}; our earlier preprint~\cite{prior} analyzed the local scalar split. Here we ask how much rate is lost by retaining a prescribed grid. Our contributions are:
\begin{enumerate}
\item We determine the minimum table size for retaining 64-QAM within \(0.002\) bit per complex use of the shaped three-format menu. At exact peaks, probability quantization raises the minimum from 13 to 14. With bounded lookup error, incompatible reports force 14 rows even without quantization. We also treat 256-QAM and compare with unrestricted capacity.
\item Under a disk limit we let each format in an APSK menu shape its ring probabilities and bound the cost of retaining 32-APSK. Per-ring phase bounds account for finite phase resolution and allow arbitrary relative rotations.
\item We separate loss to a finite bit-metric library from the gain available by switching optimized grids. A converse valid for every axis labeling distinguishes fixed rates where switching saves peak SNR from those where it cannot. A fixed-payload link test checks what the information-rate comparison predicts for a particular code.
\end{enumerate}
Section~III develops the interval bounds. Sections~IV and V apply them to square and disk peak limits; Sections~VI and VII treat scalar budgets and receiver-dependent decisions.
\section{Channel Model and Rate Criteria}
Let \(Y=X+Z\), with \(Z\sim\mathcal N(0,1)\) independent of \(X\), and \(|X|\le A\). Scalar rates are in bits per real channel use; QAM and APSK rates are in bits per complex channel use unless stated otherwise. Write \(C(A)\) for unrestricted capacity, \(C_2(A)\) for the rate of equiprobable \(\{-A,A\}\), and \(C_3(A)\) for the maximum mutual information on \(\{-A,0,A\}\). By symmetry and concavity we may give zero mass \(p\) and each peak mass \((1-p)/2\), optimizing over \(0\le p\le1\). Write \(L_k(A)=C(A)-C_k(A)\), \(k=2,3\). In particular \(C_3\) does not optimize three freely located mass points.

Separate full-scale limits on the in-phase and quadrature paths give a rectangle; an instantaneous complex-envelope limit gives the disk in Section~\ref{sec:rad}. Neither includes pulse-shaping overshoot, amplifier distortion, or coding loss. A grid is the normalized set of signal points; a format menu lists the grids available to a selector. A fixed bit-metric mode additionally specifies an input distribution and a labeling.

\subsection{Independent limits on the two quadratures}
Suppose the in-phase and quadrature components each have peak \(A\) and independent unit-variance Gaussian noise, with no shared power constraint. The feasible complex input lies in a square. As in the componentwise model of~\cite{ikeda}, conditional independence of the outputs given the inputs and entropy subadditivity give
\[
 I(X_I,X_Q;Y_I,Y_Q)\le I(X_I;Y_I)+I(X_Q;Y_Q).
\]

Independent scalar maximizers attain equality. This holds both for the full square and for a Cartesian grid, even if joint shaping of the grid is allowed.

\subsection{Circular envelope limit}
Let \(Z\sim\mathcal N(0,I_2)\) and \(\|X\|\le A\); rates are in bits per complex use and peak signal-to-noise ratio is \(A^2/2\). The disk model and discrete radial structure were studied by Shamai and Bar-David~\cite{disk}; Dytso et al.~\cite{sphere} characterized the low-amplitude single-sphere regime. Let \(\mathcal U_r\) denote uniform phase on the circle of radius \(r\). We compare unrestricted disk capacity first with \(\mathcal U_A\), and then with \(p\delta_0+(1-p)\mathcal U_A\), optimizing \(p\).

The direct rate-budget and menu comparisons use the bounds proved here. Exact attainment by odd-order PAM (Corollary~\ref{cor:odd}) uses the earlier scalar support theorem~\cite{prior}. The radius enclosures in Section~\ref{sec:box} and the local scalar predictor in Section~\ref{sec:budget} use the earlier analysis~\cite{archive}. The certified intervals identify where a decision holds; a sign change across a gap brackets a tie without proving it is unique.

\section{Certifying Rate Differences on Intervals}\label{sec:method}

\subsection{From endpoint rates to closed intervals}
Use nats for the proof and set \(s=A^2\). For a fixed normalized law \(P\) on \([-1,1]\), put \(J_P(s)=I(U;\sqrt{s}U+Z)\), \(U\sim P\). The Gaussian estimation identities~\cite{immse,derivative} give
\begin{align*}
 J'_P(s)&=\tfrac12\E[\Var(U\mid Y)],\\
 J''_P(s)&=-\tfrac12\E[\Var(U\mid Y)^2]\in[-1/2,0].
\end{align*}
The bound follows from \(|U|\le1\). For a family \(\mathcal F\) fixed in normalized coordinates let \(V_{\mathcal F}(s)=\sup_{P\in\mathcal F}J_P(s)\).
\begin{lemma}\label{lem:chord}
On \(s\in[l,r]\), let \(B_l,B_r\) upper-bound \(V_{\mathcal F}\) at the endpoints and let \(P\) be one feasible law for a second family \(\mathcal G\). Then
\begin{align*}
 V_{\mathcal F}(s)-V_{\mathcal G}(s)
 \le \max_{t=l,r}\{B_t-J_P(t)\}+(r-l)^2/16 .
\end{align*}
\end{lemma}
\begin{proof}
Each \(J_P(s)+s^2/4\) is convex; hence so is their supremum. The chord of \(B_l,B_r\) plus \((s-l)(r-s)/4\) thus bounds \(V_{\mathcal F}\) from above. Concavity of the single feasible \(J_P\) bounds \(V_{\mathcal G}\) from below by its endpoint chord. Subtracting proves the claim. The same normalized law must be used at both ends of the lower chord; interpolating independently optimized endpoint rates need not work.
\end{proof}
For the upper envelope use unrestricted inputs as \(\mathcal F\); for the lower envelope exchange the families and negate the result. Divide the final difference by \(\ln 2\). The penalty uses squared-amplitude endpoints.

\subsection{Global bounds at one amplitude}
For a symmetric reference input with atoms \(x_j\) and weights \(p_j\), let \(Q\) be its output, \(M(y)=\sum_jp_j\exp(x_jy-x_j^2/2)\), and \(d_Q(x)=D(\mathcal N(x,1)\Vert Q)\). In nats,
\[
 d_Q(x)=x^2/2-\E[\log M(x+Z)] .
\]
The reference rate equals \(\sum_jp_j d_Q(x_j)\). For any input \(P\) with output \(f_P\), the identity \(\int d_Q(x)\,dP(x)=I(P)+D(f_P\Vert Q)\) implies \(C\le\max_{0\le x\le A}d_Q(x)\) in nats. For the ternary family only \(0,A\) need be tested. The binary rate is obtained directly. Numerical optimization proposes laws; the weights and normalized radii are rounded to feasible rationals before evaluation. No optimality assumption about these proposals enters the inequalities.

Since \((\log M)''\) is the variance of a tilted distribution supported on \([-A,A]\), \(d_Q''\ge1-A^2\). On a spatial interval of width \(w\), the larger endpoint divergence plus \(\max(0,A^2-1)w^2/8\) bounds the divergence throughout. All leaves of the dyadic subdivision are retained; a depth limit can loosen but cannot invalidate the bound.

\subsection{Integration error and coverage}
The endpoint evaluations use ball arithmetic on the mesh \(y=j/24\), \(|y|\le16\). Choose \(B=4.1\), \(d=1/4\), and let \(\phi\) be the standard Gaussian density. For \(y=t+iu\), \(|u|\le d\), we have \(Bd<\pi/2\) and
\begin{align*}
 \Re M(y)&\ge\cos(Bd)\exp(-B|t|-B^2/2),\\
 |M(y)|&\le\exp(B|t|),\qquad |\arg M(y)|\le Bd .
\end{align*}
Consequently the integral of \(|\phi(y-x)\log M(y)|\) on a horizontal line in the strip is bounded by
\[
 e^{d^2/2}\{B(B+1)+B^2/2-\log\cos(Bd)+Bd\}<100.
\]
The real-line trapezoidal bound~\cite[Thm.~5.1]{trap} gives a discretization error at most \(200/(\exp(2\pi d\cdot24)-1)\). On the real axis \(|\log M(t)|\le B|t|+B^2/2\). Beyond \(16\) the corresponding Gaussian majorant decreases; bounding the omitted sums by the two tail integrals gives \(2\phi(v)(B+3B^2/(2v))\), \(v=16-B\). The sum of these two errors is below \(8.49\times10^{-15}\) nat per divergence. Both are included before taking maxima or differences.

\subsection{Disk endpoints}

For a normalized input in the unit disk, let \(K_Y=\operatorname{Cov}(U\mid Y)\). The vector estimation identity gives \(J''_P(s)=-\E\operatorname{tr}(K_Y^2)/2\)~\cite{vector}. Since \(0\le\operatorname{tr}K_Y\le1\), the same chord penalty applies with \(s=A^2\). A rotationally invariant reference output makes divergence radial; the bound on its directional second derivative is unchanged because any projected symbol lies in \([-A,A]\). The dual maximum therefore covers the whole disk, not just inputs constrained to rings.

For ring radii \(r_j\) and weights \(p_j\), set \(M(t)=\sum_jp_j e^{-r_j^2/2} I_0(r_j t)\). The divergence at radius \(x\) in nats is \(x^2/2\) minus
\[
 \int_0^\infty t e^{-(t^2+x^2)/2}I_0(tx)\log M(t)\,dt .
\]
With \(B=4.1\), a 20-node Gauss--Legendre rule on 64 panels covering \([0,16]\) and the Bessel series through index 120 give a total error below \(6.32\times10^{-15}\) nat per divergence. Section~S1 of the supplement bounds the panel, truncation, and series errors separately.

\subsection{Decision procedure and its limits}

Given normalized families, a peak range and budget \(\varepsilon\) (zero for ordering), we classify cells as follows.
\begin{enumerate}
\item Tile the range in \(s=A^2\). At each endpoint find feasible input laws and certified dual upper bounds for both families.
\item Freeze one feasible normalized law across each cell. Evaluate its rate at both endpoints and use Lemma~\ref{lem:chord} for the upper comparison. Exchange the families and negate for the lower comparison.
\item Accept the cell when its upper difference is at most \(\varepsilon\), or label it over budget when its lower difference strictly exceeds \(\varepsilon\). Otherwise improve the endpoints or subdivide. Return every unresolved cell.
\end{enumerate}

\begin{proposition}[Deciding a strict rate budget]
On a compact squared-amplitude interval, suppose arbitrarily accurate feasible endpoint laws and dual upper bounds are available for both families. A uniform strict budget margin is decidable with finitely many cells and sufficiently accurate endpoints.
\end{proposition}
\begin{proof}
Let \(h\) bound cell widths in \(s\), and let feasible and upper endpoint errors each be at most \(\eta\) nats. Both optimal values and individual normalized-law rates are nondecreasing and \(1/2\)-Lipschitz. Thus the feasible law chosen at the left, evaluated at either endpoint, falls below the second family's value at any cell point by at most \(\eta+h/2\). Each first-family upper endpoint is at most \(\eta+h/2\) above its value at that point. The upper comparison therefore exceeds the true difference by at most \(2\eta+h+h^2/16\); reversing roles proves the lower estimate. Choose errors smaller than the strict margin. In general only the curvature penalty is quadratic in \(h\). A fixed, nonvanishing endpoint relaxation such as a loose phase bound need not resolve a comparison under grid refinement alone.
\end{proof}

\section{Switching Under Separate Quadrature Limits}\label{sec:box}
Let \(U_M\) and \(S_M\) denote the uniform and optimized rates on the normalized real alphabet \(\{-1+2j/(M-1):0\le j<M\}\), \(M=2,4,8,16\). Shaping allows zero probabilities. In the square model the complex peak energy and noise energy are \(2A^2\) and 2: linear peak SNR is \(A^2\). Complex rates and gaps are twice their real counterparts.
\subsection{A retention criterion for any finite menu}
Let \(V_G(A)\) denote the optimized rate on a normalized grid \(G\). For a finite menu \(\mathcal M\) containing \(G\), its retention cost per real use satisfies
\[
 0\le \max_{H\in\mathcal M} V_H - V_G \le C-V_G .
\]
If \(G\) contains every menu grid, the left difference is zero even when \(V_G<C\). For nonnested grids the next two results give an exact attainment test and a menu-independent upper bound.
\begin{theorem}[Support containment]\label{th:contain}
For \(A>0\), let \(P_A^*\) be the optimal scalar input law in physical coordinates. Then \(V_G(A)=C(A)\) if and only if \({\rm supp}(P_A^*)\subseteq AG\). If \(G\) contains the normalized support at \(A_0\) and another grid \(H\) does not, \(V_G>V_H\) throughout a neighborhood of \(A_0\).
\end{theorem}
\begin{proof}
Gaussian convolution is injective and output entropy is strictly concave, so the capacity-achieving input is unique. The compact grid simplex attains its maximum: if that maximum equals capacity, its maximizer must be \(P_A^*\). Conversely, containment makes \(P_A^*\) feasible. Continuity preserves the strict ordering near \(A_0\).
\end{proof}
\begin{proposition}[Cost of moving optimal support]\label{pr:move}
Let \(X\sim P_A^*\). Move each atom \(x\) to a grid point \(g(x)\in AG\), leaving any endpoints fixed. Put \(\delta_x=g(x)-x\) and let \(v_x\) bound \(\E_Z\Var(X\mid Y=t+Z)\) for \(t\) between \(x\) and \(g(x)\), under the optimal output model. In bits per real use,
\[
  0\le C(A)-V_G(A)\le \frac{\E[v_X\delta_X^2]}{2\ln 2}.
\]
In particular \(v_x=A^2\) always suffices.
\end{proposition}
\begin{proof}
In nats let \(d(t)=D(\mathcal N(t,1)\Vert f_*)\), with \(f_*\) the optimal output density. At every interior support atom \(d(x)=C_{\rm nat}\) and \(d'(x)=0\) by the capacity optimality condition. Differentiating the Gaussian mixture gives \(d''(t)=1-\E_Z\Var(X\mid Y=t+Z)\). Taylor's bound thus gives \(C_{\rm nat}-d(g(x))\le(v_x-1)\delta_x^2/2\), also valid at fixed endpoints. Write \(f_g\) for the moved output. The MI loss of the moved law is \(C_{\rm nat}-\E d(g(X))+D(f_g\Vert f_*)\); joint convexity bounds the last term by \(\E\delta_X^2/2\). Optimizing over grid masses cannot increase that loss.
\end{proof}
For equispaced grids sharing both endpoints, \(G_m\subseteq G_L\) exactly when \(m-1\mid L-1\): each coarse step must be a whole number of fine steps. Thus a uniform 64-level DAC per axis represents 4- and 8-PAM exactly, but not 16-PAM. At a common full scale without format-dependent rescaling, the smallest uniform DAC alphabet containing all three has \(1+\operatorname{lcm}(3,7,15)=106\) levels. This counts amplitude levels, not converter bits.
\subsection{Square-grid rankings and retention costs}
\begin{figure*}[t]
\centering\includegraphics[width=.9\textwidth]{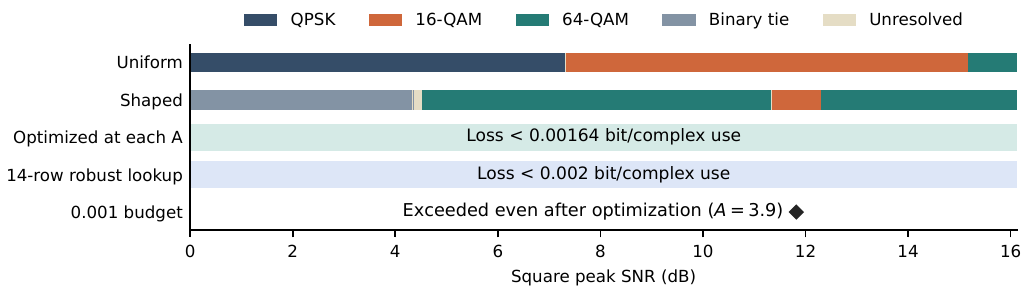}
\caption{Top: winning formats (binary tie: corners only). Bottom: loss to the best shaped format, in bits per complex use: \(<0.00164\) with per-amplitude optimization and \(<0.002\) with the error-tolerant 14-row table on \([1,6.4]\). The diamond is not a switching threshold.}\label{fig:modes}
\end{figure*}

The shaped 16- and 64-QAM grids share their corners, but neither contains the other. Their ordering can therefore depend on the amplitude.
\begin{theorem}\label{th:qam}
Among uniform QPSK, 16-QAM and 64-QAM, the respective winners are QPSK on \([1,2.322]\), 16-QAM on \([2.323,5.736]\), and 64-QAM on \([5.737,6.4]\). With shaping, the component rates satisfy
\begin{align*}
 S_8-S_4&=0 &&(1\le A\le1.644),\\
 S_8-S_4&>0 &&(1.684\le A\le3.686),\\
 S_8-S_4&<0 &&(3.689\le A\le4.123),\\
 S_8-S_4&>0 &&(4.125\le A\le6.4).
\end{align*}
\end{theorem}
The uniform decision gaps give linear peak SNRs in \((5.3916,5.3964)\) and \((32.9016,32.9132)\), versus approximately 6 and 35 in~\cite[Fig.~3]{ikeda}. Each gap contains a tie. With shaping, 16-QAM regains the lead before losing it again (Fig.~\ref{fig:modes}). At \(A=3.9\) its advantage over shaped 64-QAM is in \([0.0012789,0.0016317]\) bit per complex use.

To match the winner's symbol mutual information, 16-QAM needs \(0.12075\)--\(0.12590\) dB more peak SNR at \(A=3.0\); 64-QAM needs \(0.00633\)--\(0.00669\) dB more at \(A=3.9\). The dual and achievable bounds give opposite signs for the rate difference at amplitude factors \(t=1.014,1.0146\) and \(1.00073,1.00077\), respectively. Monotonicity and continuity bracket \(20\log_{10}t\).

\begin{proof}
For a shaped alphabet, a feasible rational mass vector and the maximum reference divergence over the permitted radii bound the optimized rate. Uniform rates are enclosed directly. For unrestricted capacity the primal proposal uses a finite grid, but the dual is evaluated over the entire interval. Apply Lemma~\ref{lem:chord} in each direction on 959 closed cells for each uniform and shaped pair. Directly comparing \(U_8\) and \(U_2\) also gives \(U_8<U_2\) through 2.687 and \(U_8>U_2\) from 2.688 on the studied range; this crossing does not change the winning modulation.

For exact equality, use the equiprobable binary output as a dual reference. Its divergence at \(Au\) minus its divergence at \(A\) is
\begin{align*}
 H(A,u)={}&A^2(u^2-1)/2-\E\log\cosh(A^2u+AZ)\\
           &+\E\log\cosh(A^2+AZ).
\end{align*}
On \([a,b]\), the amplitude derivative has absolute value at most \(5b+2\), since \(|\tanh|\le1\) and \(\E|Z|<1\). A ball evaluation at the midpoint with this derivative margin gives \(H\le0\) at every interior alphabet point throughout the stated tie interval. The binary input thus attains the dual for both shaped alphabets. For integration up to \(A=6.4\), use \(B=6.4\), \(d=1/5\), mesh \(1/32\), and truncation at \(\pm22\) in the estimates of Section~\ref{sec:method}. Then \(Bd<\pi/2\), the horizontal integral bound is below 100, and the combined error per divergence is below \(6.88\times10^{-16}\) nat.
\end{proof}

\begin{corollary}[One shaped square grid]\label{cor:onegrid}
For \(1\le A\le6.4\), retaining 64-QAM and adapting its probabilities loses less than \(0.00164\) bit per complex use relative to the best of shaped QPSK, 16-QAM, and 64-QAM. Relative to the best of uniform QPSK, 16-QAM, and 64-QAM, retaining uniform 64-QAM costs at least \(0.2\) bit per complex use throughout \([1,4.228]\) and more than \(0.5\) bit per complex use throughout \([1.125,1.772]\).
\end{corollary}
\begin{proof}
Because 8-PAM contains both peaks, \(S_8\ge S_2\). The product-grid deficit is therefore \(2\max(0,S_4-S_8)\). Over the 959 cells of Theorem~\ref{th:qam}, the largest upper bound on this deficit is \(0.001632228326\) bit per complex use. With uniform inputs the deficit is \(2\max(0,U_2-U_8,U_4-U_8)\). On each cell take the maximum of zero and the two certified lower bounds on \(2(U_2-U_8)\) and \(2(U_4-U_8)\). The minimum of these cell bounds exceeds \(0.200248\) on the 665 cells covering \([1,4.228]\) and \(0.500378\) on the 154 cells covering \([1.125,1.772]\). On \([1.432,1.436]\), QPSK alone beats uniform 64-QAM by more than \(0.55\) bit per complex use. Neither menu comparison measures the gap to unrestricted capacity.
\end{proof}

Probabilistic amplitude shaping adapts the rate on a fixed constellation~\cite{pas}. Corollary~\ref{cor:onegrid} bounds the additional gain from switching grids after shaping, even over the interval where 16-QAM outperforms 64-QAM under the same peak constraint.

\subsection{A finite table in place of online shaping}
The report selects a row of Table~\ref{tab:lookup}, not the grid scale. Each axis splits mass \(n_j/256\) equally between \(\pm jA/7\), \(j=1,3,5,7\). The budget is for symbol mutual information. In LDPC/PAS simulations at 2.5 net bits per complex use, neither retained-grid implementation met the 1\% block error rate (BLER) target at any tested in-range SNR; at 14.50~dB, an in-tolerance switch from row 12 to 13 raised the observed BLER with the native code (supplement, Sec.~S8).

\begin{table}[t]
\caption{Robust 64-QAM lookup. Select by estimated amplitude up to \(T\) (first interval starts at 1). The upper bound \(u\) includes peak-SNR errors of \(\pm0.02795\) dB and is in \(10^{-3}\) bit per complex use.}\label{tab:lookup}
\centering\small
\begin{tabular}{r c r r}\toprule
\(T\)&\((n_1,n_3,n_5,n_7)\)&True-peak cells&\(u\)\\\midrule
1.725 & (0,0,0,256) & 75 & 1.9091\\
1.840 & (14,0,0,242) & 15 & 1.9410\\
1.974 & (27,0,0,229) & 17 & 1.9706\\
2.151 & (40,0,0,216) & 24 & 1.9731\\
2.376 & (52,0,0,204) & 27 & 1.9688\\
2.682 & (63,0,0,193) & 39 & 1.9802\\
3.122 & (73,0,0,183) & 55 & 1.9852\\
3.364 & (72,12,0,172) & 38 & 1.9844\\
3.673 & (59,37,0,160) & 48 & 1.9865\\
4.116 & (49,58,0,149) & 121 & 1.9858\\
4.773 & (43,74,0,139) & 118 & 1.9849\\
5.323 & (45,80,2,129) & 130 & 1.9828\\
5.838 & (49,73,18,116) & 138 & 1.9860\\
6.400 & (53,66,31,106) & 120 & 1.9645\\
\bottomrule\end{tabular}
\end{table}

The grid is fixed; its active points may change by row. Since \(S_8\ge S_2\), a row \(P\) loses \(2[\max(S_4,S_8)-J_P(A^2)/\ln2]\).

Each report selects one stored law without interpolation; decision regions need not be contiguous. A selected row must meet the budget at every compatible true peak.

\begin{theorem}[Minimum number of stored laws]\label{th:rows}
Let the two axes have equal peaks \(A\in[1,6.4]\). To stay within \(0.002\) bit per complex use of the best shaped three-format menu, the minimum number of fixed 64-QAM joint laws is 13 at known \(A\) and 14 when the selector observes only \(\hat A\) with \(|20\log_{10}(\hat A/A)|\le0.02795\). For product rows with equiprobable signs and common axis magnitude probabilities in steps of \(1/256\), the minimum is 14 in both cases.
\end{theorem}
\begin{proof}
Consider any joint row. Average its two normalized axis marginals and symmetrize under sign reversal to obtain \(p\). By Section~II-A, concavity, and channel symmetry, the product \(p\otimes p\) achieves at least the joint row's rate at every equal peak. Thus it suffices to exclude the same \(p\) at two peaks.

Let \(\Delta_t(p)\) be the complex menu loss of this product at peak \(t\). For \(t=a,b\), let \(\ell_t\) be a feasible scalar menu rate in nats and \(d_t(j)\) the divergence at \(tj/7\) to a symmetric reference output (\(j=1,3,5,7\)). With bars denoting the same convex combination of the two states, Section~III-B gives
\[
 \max\{\Delta_a(p),\Delta_b(p)\}
 \ge \frac{2}{\ln 2}\bigl[\bar\ell-\max_j\bar d(j)\bigr].
\]
The maximum uses one magnitude for both states. At known peaks, all 78 pairs among 13 amplitudes exclude sharing; a \(1/512\) table attains 13 rows. On the \(1/256\) lattice, 14 amplitudes are pairwise incompatible (supplement, Sec.~S7).

With lookup error, take 14 reports. For each pair use one compatible true peak per report: a common row must serve both. Even the weakest of the 91 pair bounds is \(0.002010866178>0.002\). Conversely, Table~\ref{tab:lookup} and Lemma~\ref{lem:chord} give an upper bound of \(0.001986445795<0.002\) over all 965 expanded true-peak cells.
\end{proof}

\begin{corollary}[Budget interval]\label{cor:plateau}
For every budget in \([0.001998,0.002005]\) bit per complex use, the minima at known and estimated peaks remain 13 and 14 for arbitrary joint laws, and 14 and 14 for the quantized product class.
\end{corollary}
Both constructions meet the lower endpoint; the pairwise exclusions still hold at the upper endpoint. These are sufficient endpoints, not asserted breakpoints.

\begin{corollary}[Unequal peaks and lookup error]\label{cor:guard}
With independent Gaussian noises and no shared power constraint, let \(A_I,A_Q\in[1,6.4]\) be the peaks in their respective noise-standard-deviation units. Select one row per axis from Table~\ref{tab:lookup}. If the per-axis peak-SNR error is at most \(0.02795\) dB in magnitude, the loss is below \(0.002\) bit per complex use against even independently selected, optimally shaped 2-, 4-, or 8-PAM grids. Estimates select rows only, not physical amplitudes or receiver metrics.
\end{corollary}
\begin{proof}
Clip each estimate to \([1,6.4]\); clipping cannot increase its log-distance to the true peak. For each axis the certified loss is less than half the tabulated doubled bound. The two losses add by Section~II-A.
\end{proof}

For per-axis errors within \(\pm0.25\) dB, Table~\ref{tab:lookup} gains more than \(0.12806\) bit per complex use over uniform 64-QAM on \([1,4.228]\), a different benchmark from the \(0.002\)-bit shaped-menu budget (supplement, Sec.~S7).

\subsection{Applications of the support criterion}
By the binary optimality criterion~\cite[Thm.~2]{sphere}, every grid containing both peaks attains capacity through the first transition \(A_1\). This extends the independently checked binary tie in Fig.~\ref{fig:modes} to \(A_1\simeq1.666\). Let \(A_2\simeq2.90746\) denote the ternary split.
\begin{corollary}\label{cor:odd}
On \(A_1<A\le A_2\), every peak-spanning equispaced odd-order PAM with at least three levels attains capacity after probability shaping, whereas every even order is strictly suboptimal.
\end{corollary}
\begin{proof}
The scalar support theorem in~\cite[Thm.~1]{prior} gives the two peaks and a positive atom at zero throughout this interval, including \(A_2\). Exactly the odd grids contain all three points. Apply Theorem~\ref{th:contain}.
\end{proof}
At \(A_1\) the zero mass is still absent. Products give the square-channel result.

On the continuous four-point branch the archived enclosures~\cite{prior,archive} put the normalized inner radius below \(1/7\) at \(3.016\) and above it at \(3.020\). Somewhere between these endpoints 8-PAM thus contains the full support and 4-PAM does not. Theorem~\ref{th:contain} gives strict local dominance.

On the archived four-point branch, replacing \(A^2\) in Proposition~\ref{pr:move} by a certified local posterior-variance bound proves a \(0.001\)-bit complex capacity budget for 8-PAM on both axes throughout \([2.998,3.042]\). The test loosens away from support alignment (technical supplement, Sec.~S2).

\subsection{A larger grid and an unrestricted benchmark}
Any alternative feasible input gains at most \(2(C-S_M)\) over optimally shaped square \(M^2\)-QAM in symbol mutual information. For 64-QAM the unrestricted gap is below \(0.00840,0.01094,0.03731\) bit per complex use on \([1,3],[1,4.5],[1,6.4]\), respectively. For the shaped 16-/64-/256-QAM menu, retaining 256-QAM costs less than \(0.000402\) throughout \([1,18]\) (up to \(25.1\) dB); its unrestricted gap is below \(0.01015\). Shaped 64-QAM nevertheless leads on both \([2.978,3.066]\) and \([4.40625,4.59375]\).

\begin{figure*}[t]
\centering\includegraphics[width=.98\textwidth]{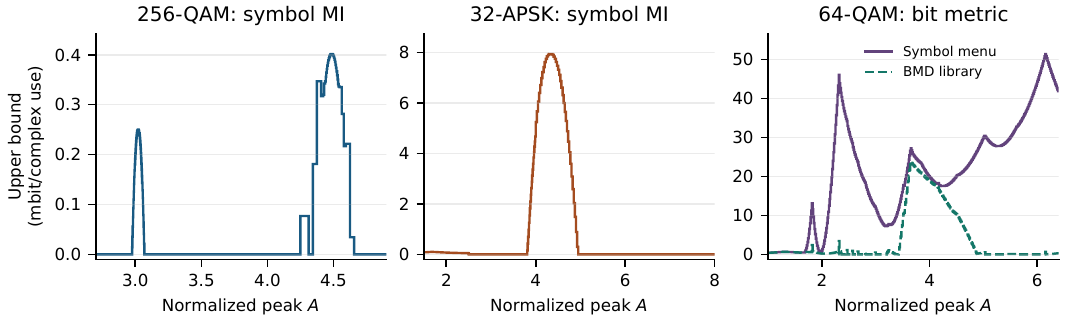}
\caption{Closed-cell upper bounds in millibits per complex use (different vertical scales; linear peak SNR is \(A^2\) for square grids and \(A^2/2\) for the disk). Left: shaped 256-QAM versus its symbol menu (local zoom; the bound holds on the full interval \([1,18]\)). Center: ring-shaped 32-APSK versus its disk menu. Right: one scheduled 64-QAM bit-metric receiver versus the labeled library and the optimized square symbol menu.}\label{fig:retention}
\end{figure*}

Since \(3\mid15\), only 64-QAM can improve on shaped 256-QAM. On 427 cells we use finite-alphabet duals and feasible laws; the unrestricted dual maximizes over the entire interval. The strip parameters are \(B=18,d=1/14\), mesh \(1/64\), cutoff \(32\). Conditional least squares and Jensen's inequality give \(\E\Var(U\mid Y)^2\le\E(U-Y/\sqrt{s})^4=3/s^2\), sharpening the chord correction by \(\min(1,3/s^2)\). The technical supplement, Sec.~S1, derives the integration and spatial interpolation bounds; Fig.~\ref{fig:retention} shows the budgets.

\section{Finite-Phase Signaling Under a Disk Constraint}\label{sec:apsk}\label{sec:rad}
Compare uniform 8-PSK, 16-APSK with \(4+12\) symbols, and 32-APSK with \(4+12+16\) symbols. The radii increase outwards to \(A\). For 16-APSK use \(R_2/R_1=2.85\); for 32-APSK use \(R_2/R_1=2.84\), \(R_3/R_1=5.27\), the rate-\(3/4\) geometries of the DVB-S2 specification~\cite[Tables~9 and 10]{dvb}. Each symbol is equiprobable. The comparisons allow arbitrary fixed relative rotations of the polygons, and do not model a DVB-S2 decoder or amplifier.

Here \(1.5\le A\le4\) corresponds to \(0.51\)--\(9.03\) dB peak SNR, not average \(E_s/N_0\). In units of \(A^2\), the three mean energies are \(1\), \(3/4+(1/4)/2.85^2\), and \(1/2+(3/8)(2.84/5.27)^2+(1/8)/5.27^2\).

\begin{figure*}[t]
\centering\includegraphics[width=.97\textwidth]{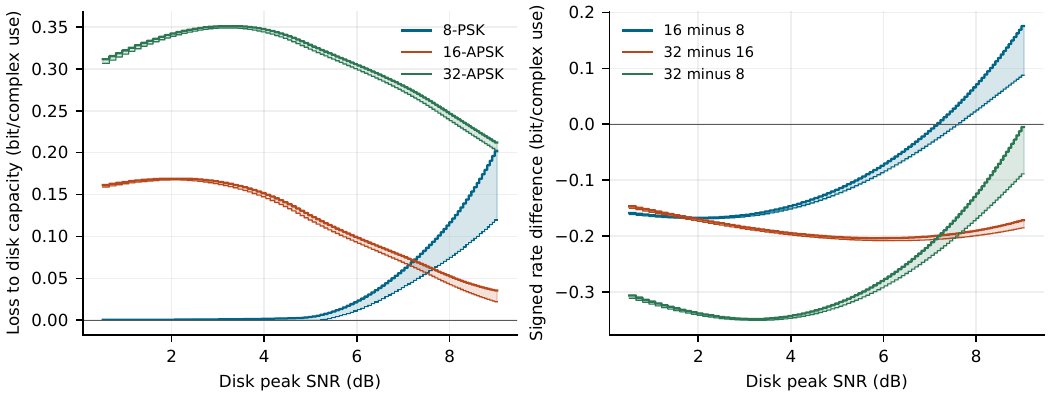}
\caption{Finite-phase bounds under a disk peak constraint. Left: loss relative to unrestricted disk capacity. Right: signed rate differences. The phase penalty uses a 2048-panel Pearson upper sum. Each band covers every relative ring rotation and every amplitude in its cells. A band containing zero does not establish a tie. Disk SNR is \(A^2/2\), unlike square-channel SNR in Fig.~\ref{fig:modes}.}\label{fig:apsk}
\end{figure*}

\begin{proposition}\label{pr:apsk}
For the specified geometries with equiprobable symbols, the 8-PSK rate strictly exceeds the 16-APSK rate on \([1.5,3.225]\); the reverse holds on \([3.4,4]\). The 32-APSK rate is strictly below both throughout \([1.5,4]\).
\end{proposition}
\begin{proof}
Let \(f\) be the finite input's output density and \(g\) the density after replacing each polygon by a circle of the same mass and uniform phase. Since \(g\) is the rotational average of \(f\), \(\int f\log g=\int g\log g\). The information lost to discretization is exactly \(D(f\Vert g)\) nats. In particular the capacity gap decomposes into the unrestricted-to-radial gap and this phase cost. Jensen's inequality gives the upper bound \(\log(1+\chi^2(f\Vert g))\), and joint convexity bounds the Pearson divergence by the ring-weighted sum of the separate divergences. The latter relaxation removes the dependence on rotation.

For \(m\) equally spaced points at radius \(r\), averaging the angular Fourier series leaves only harmonics divisible by \(m\). Orthogonality gives the single-ring divergence
\[
 2\int_0^\infty t e^{-(t^2+r^2)/2}
 \frac{\sum_{j\ge1} I_{jm}(rt)^2}{I_0(rt)}\,dt .
\]
For an upper sum use 2048 equal panels on \([0,16]\), evaluating increasing factors at the right and decreasing factors at the left. Retain orders through the first multiple \(k\) of \(m\) at least 48. The positive series gives \(I_{n+1}(z)/I_n(z)\le z/[2(n+1)]\), so the remaining squared terms are bounded by a geometric tail with ratio \((z/[2(k+1)])^{2m}<1\).

Beyond \(t=16\) the angular likelihood ratio is at most \(e^{rt}/I_0(rt)\le\pi\sqrt{e(1+rt)}\le6(1+rt)\), by integrating the angular exponential on \(|\theta|\le1/\sqrt{1+rt}\). This also bounds the conditional Pearson divergence. The radial density is at most \(t e^{-(t-r)^2/2}\). With \(v=16-r\), \(k_0=1+r/v\), the omitted divergence is thus at most
\[
 6\{k_0+r k_0^2(v+1/v)\}e^{-v^2/2}.
\]
Subtract the logarithmic phase penalty from a lower bound on the continuous-ring rate; in the other direction use the continuous-ring upper bound. The disk curvature bound then gives pairwise finite-input comparisons on 100 closed cells. Comparing instead against the unrestricted disk dual gives the capacity gaps in Fig.~\ref{fig:apsk}.
\end{proof}
Adding sixteen symbols and a third ring can therefore reduce mutual information at fixed peak. Where the 8- and 16-point bounds overlap, their sign alone gives no mode recommendation.

\subsection{Choosing the number of phases}
Let \(r\) be a ring radius in noise-standard-deviation units. For \(z=r^2\) and integer \(m\ge2\) set \(u=z/[2(m+1)]\). When \(u<1\), define
\[
 B_m(r)=\frac{2(z/2)^m}{m!}\,
 \frac{\exp\{z/2+z^2/[4(m+1)]\}}{1-u^m}.
\]
\begin{proposition}\label{pr:count}
For regular polygons with counts \(m_j\), radii \(r_j\) and masses \(p_j\), the loss relative to continuous phase on the same rings is at most \(\log_2(1+\sum_jp_j B_{m_j}(r_j))\) whenever the displayed bounds are defined. In particular \(\sum_jp_jB_{m_j}(r_j)\le2^\varepsilon-1\) suffices for a phase budget of \(\varepsilon\) bit/complex use.
\end{proposition}
\begin{proof}
Drop \(I_0(rt)\ge1\) from the denominator of the single-ring Pearson integral. The Gaussian radial integral of \(I_k(rt)^2\) with weight \(t e^{-t^2/2}\) equals \(e^z I_k(z)\): expand the angular autocorrelation of \(e^{rt\cos\theta}\) in Fourier modes and integrate. Equivalently the generating function after integration is \(e^{z(1+\cos\theta)}\), since the angular average before integration is \(I_0(2rt\cos(\theta/2))\). Hence the divergence is bounded by \(2e^{z/2}\sum_{j\ge1}I_{jm}(z)\). The positive series gives \(I_m(z)\le(z/2)^m e^{z^2/[4(m+1)]}/m!\); each later harmonic is bounded relative to its predecessor by \(u^m\). Sum the tail and apply the mixture bound. A ring at radius zero has no phase cost.
\end{proof}
\begin{table}[t]
\caption{Sufficient phases on one ring of radius \(r\) for the indicated phase-loss budget in bits per complex use.}\label{tab:counts}
\centering\small\begin{tabular}{lcrrrr}\toprule
Method&Budget&\(r=1\)&2&3&4\\\midrule
Closed form&\(10^{-2}\)&5&10&20&33\\
&\(10^{-3}\)&6&12&21&34\\\midrule
Pearson integral&\(10^{-2}\)&4&6&8&11\\
&\(10^{-3}\)&5&8&10&13\\\bottomrule
\end{tabular}
\end{table}
Table~\ref{tab:counts} compares Proposition~\ref{pr:count} with the 2048-panel Pearson integral in the proof of Proposition~\ref{pr:apsk}. For a single ring the bound of Huleihel et al.~\cite[Lemma~1, eq.~(14a)]{huleihel} is \(r^2\sqrt{(1-\operatorname{sinc}(\pi/m))/2}/\ln 2\) bits per complex use, where \(\operatorname{sinc}(x)=\sin(x)/x\): the average and peak SNRs both equal \(r^2/2\). For the same radius \(r=2\) and \(m=8\) equiprobable phases, that bound is at most \(0.651673\), while the Pearson integral gives at most \(0.000168361\) bit per complex use. Both bound the loss relative to continuous phase on that ring, not the loss relative to disk capacity.

\subsection{Changing the rings or their probabilities}
The preceding rankings hold for equiprobable symbols and the indicated radii. Hold both radii of 16-APSK fixed, but give its inner ring mass \(1/16\) instead of \(1/4\), with uniform phases within each ring. This single fixed law beats 8-PSK by at least \(0.00150\) bit/complex use on \([2.775,4]\). Thus on \([2.775,3.225]\) the change of weights alone reverses the certified decision. With inner-ring masses of \(1/4\) and \(1/16\), the mean symbol energies are approximately \(0.78078A^2\) and \(0.94519A^2\), respectively; the comparison fixes peak amplitude, not average power. Alternatively, keep all 16 symbols equiprobable but change the outer-to-inner radius ratio from \(2.85\) to \(2\). This gains at least \(0.000148\) bit/complex use over the standard geometry throughout \([1.5,2.975]\). Both claims follow by using the modified ring law for the lower endpoint chord and the competitor's rotationally averaged output for its upper bound. Neither ratio nor mass is asserted optimal.

If zero masses are permitted, the probability-optimized 16-point menu already beats 8-PSK throughout \([1.5,4]\): use its outer 12 phases alone. To see a strict difference even at low amplitude, write \(D_m(r)\) for the phase loss of the regular \(m\)-gon in nats. Gaussian degradation orders each \(D_m\) in \(r\) by data processing applied to the finite and continuous outputs. For eight phases choose the angular origin at a symbol and put
\[
 c_8(r)=\int_0^\infty t e^{-(t^2+r^2)/2}I_8(rt)\,dt .
\]
This is the mean of \(\cos(8\theta)\) under the finite output, whereas the continuous output has uniform angle. The variational lower bound on relative entropy, tested at \(\tau\cos(8\theta)\), gives \(D_8\ge\tau c_8-\log I_0(\tau)\ge\tau c_8-\tau^2/4\). Choose \(\tau=2c_8\). On each cell \([a,b]\) the outer-only advantage is consequently at least \(\{c_8(a)^2-\log(1+\chi_{12}^2(b))\}/\ln2\). A positive lower panel sum for \(c_8\) on \([0,16]\) may discard the tail. On all 100 cells the resulting lower bound exceeds \(2.17\times10^{-7}\) bit/complex use. The outer-only distribution witnesses this menu bound; the \(1/16\) construction above improves the rate with both rings active.

\subsection{Keeping a single shaped APSK format}
Allow the ring masses of each format to adapt, keeping equal probabilities within each ring. On \([1.5,8]\), retaining 32-APSK instead of the best of 8-PSK, shaped 16-APSK and shaped 32-APSK costs less than \(0.00795\) bit per complex use. This is not pointwise dominance: on \([4.10,4.125]\) shaped 16-APSK leads by more than \(0.00102\) bit per complex use. With equiprobable symbols, in contrast, retaining 32-APSK loses more than \(0.17169\) against the best equiprobable mode throughout \([1.5,4]\). A \(0.004\)-bit full-range budget is impossible even for one fixed choice of rotations. At \(A=4.2\), with the first phase on each \(m\)-point ring at \(\pi/m\), direct Cartesian integration puts the optimized 16-APSK advantage over 32-APSK in \((0.00572,0.00575)\) bit per complex use.

For the upper retention bound we compare a feasible three-ring law against the two alternative formats; the retained format contributes zero to its own optimized deficit. A radial reference bounds each rival by its maximum divergence at the allowed radii. For the lower law subtract \(\sum_jw_j\log(1+\chi_j^2)\) nats from the continuous-ring rate; joint convexity gives this penalty for any relative ring rotations. Freezing the lower masses on each of 410 cells permits the endpoint chord comparison. Above \(A=4\) we enlarge the radial cutoff to 20, halve the panel width to \(1/8\), and retain Bessel indices through 260. The analytic disk has radius \(3/16\), so \(8(3/16)<\pi/2\). The technical supplement, Sec.~S2, gives the error bounds for this extension and the fixed-rotation counterexample.

\subsection{Continuous-ring benchmarks}

\begin{theorem}\label{th:rad}
The loss from retaining the outer circle is at most \(0.000979563\) on \([2.45338,2.542]\) and at least \(0.001017029\) on \([2.544,3.42035]\). Retaining the outer circle and zero costs at most \(0.000993811\) on \([3.42034,3.573]\) and at least \(0.001009741\) on \([3.575,4]\). All bounds are in bits per complex use.
\end{theorem}
\begin{proof}

The 96 outer-circle cells tile \([2.45338,3.42035]\); the 108 circle-plus-zero cells tile \([3.42034,4]\). Lemma~\ref{lem:chord} extends the endpoint bounds to these closed cells. The extremal integer bounds for both decisions are in the technical supplement, Sec.~S4.
\end{proof}

\section{Scalar Budgets and Fixed-Spacing Replacements}\label{sec:budget}

\begin{theorem}\label{th:switch}
For a budget of \(10^{-3}\) bit/use the following hold:
\begin{align*}
 L_3(A)&\le 0.000999618 &&(2.90746\le A\le3.0370),\\
 L_3(A)&\ge 0.001001053 &&(3.0371\le A\le4.02128),\\
 L_2(A)&\le 0.000972459 &&(1.6659\le A\le1.724),\\
 L_2(A)&\ge 0.001003696 &&(1.725\le A\le2.90747).
\end{align*}
\end{theorem}
Continuity gives at least one ternary budget crossing in \((3.0370,3.0371)\). Table~\ref{tab:budgets} gives certified intervals for four budgets, not support transitions.
\begin{proof}
Apply Lemma~\ref{lem:chord} on the 94 binary and 118 ternary cells; the extrema in supplement Sec.~S4 give both inequalities for each input.
\end{proof}

\begin{table}[t]
\caption{Shaped 3-PAM on \([2.90746,4.02128]\): certified safe prefixes and over-budget suffixes, endpoints included. The intervening gaps are unresolved.}\label{tab:budgets}
\centering\begin{tabular}{rrr}\toprule
Budget (bit/use)&Safe through \(A\)&Over budget from \(A\)\\\midrule
0.0005&2.9970&3.0011\\
0.0010&3.0370&3.0371\\
0.0020&3.0886&3.0927\\
0.0050&3.1942&3.1963\\\bottomrule
\end{tabular}
\end{table}

\subsection{When equispaced four-level signaling helps}

Let \(C_{4,\rm eq}(A)\) be the maximum rate on \(\{-A,-A/3,A/3,A\}\). Define \(D(A)=C_{4,\rm eq}(A)-C_3(A)\), in bits per real use. Both alphabets can change their masses with \(A\); neither can move a symbol at a given peak.
\begin{proposition}\label{pr:pam}
On \([2.90746,3.2737]\), \(D(A)<0\); on \([3.2738,4.02128]\), \(D(A)>0\). Throughout \([2.90746,4.02128]\),
\[
   C(A)-C_{4,\rm eq}(A)\ge 0.001638 \quad\text{bit/real use}.
\]
\end{proposition}
\begin{proof}
Bound each optimized rate by a feasible input below and by the maximum conditional divergence on its alphabet above. For capacity, maximize over the peak interval. Apply Lemma~\ref{lem:chord} to each difference in both directions with the lower law fixed in normalized coordinates.

On the 401-cell cover the upper bound on \(D\) is negative on the left and its lower bound is positive on the right. The capacity-gap lower bound exceeds \(0.001638\) bit per real use throughout (technical supplement, Sec.~S4).
\end{proof}
Thus equispaced 4-PAM is worse than ternary signaling on \([3.0371,3.2737]\), after ternary signaling already misses the budget. It improves the rate on \([3.2738,4.02128]\) but still misses the budget. The earlier local predictor~\cite{prior,archive} places the ternary budget crossing at \(3.03817\), inside the certified over-budget interval.

\section{Receiver Dependence}
\subsection{A matched bit-metric comparison}\label{sec:bmd}
For bit-interleaved coded modulation~\cite{bicm} with one-to-one labels \(B=(B_1,\ldots,B_k)\), the matched bit-metric decoding (BMD) rate is \([H(B)-\sum_i H(B_i|Y)]_+\)~\cite{bmd}; it can differ from conventional generalized mutual information for dependent bit levels. At \(A=3.9\), row~10 of Table~\ref{tab:lookup}, \((49,58,0,149)/256\), gives symbol mutual information \(3.01695\) and binary-reflected Gray BMD \(2.53235\) bits per complex use by numerical integration. The loss is \(0.48460\), or \(0.09744\) with the best of all \(8!\) axis labelings for this input. The interval bounds below use different laws.

Under matched bit-metric decoding, fix the inner-to-outer pair masses on each axis at \((0.420,0.580)\) for 4-PAM and \((0.190,0.230,0,0.580)\) for 8-PAM, approximating the laws that maximize symbol mutual information at \(A=3.9\). With binary-reflected Gray labels in increasing coordinate order, the 16-QAM BMD rate exceeds the 64-QAM BMD rate by \(0.4549\)--\(0.5195\) bit per complex use throughout \([3.689,4.123]\). Keeping both input laws and the 4-PAM labels fixed, relabel the 8-PAM coordinates as \(0,4,1,3,2,6,5,7\). Adjacent active symbols now differ by one bit, and the BMD-to-BMD gap narrows to \([0.0952,0.1317]\) bit per complex use.

For the certificate let \(J\) be the fixed-law mutual information in nats and \(J_{ib}\) the mutual information conditional on \(B_i=b\). The untruncated bit-metric rate is
\[
 F_k=kJ-\sum_{i,b}p_{ib}J_{ib}+H(B)-\sum_i H(B_i).
\]
This follows by the chain rule; zero-probability terms are omitted. Each \(J\), including for an asymmetric conditional alphabet, has second derivative in \([-1/2,0]\) with respect to \(s=A^2\). Thus \(|F_k''|\le k/2\) without assuming BMD concavity. The signed scalar difference for two and three label bits differs from its chord by at most \(5(\Delta s)^2/16\) nats. The endpoint computations include the scalar integration error for each conditional law and verify positivity of both raw rates throughout each cell before subtracting; conversion to product-channel bits multiplies the final interval by \(2/\ln2\).

Let \(B_M\) be the fixed labeled \(M\)-PAM BMD rate in bits per real use. In Table~\ref{tab:receiver}, \(2S_N\) bounds every product BMD rate on the competing square grid.
\begin{table}[t]
\caption{Fixed-input BMD rate minus maximum competing symbol mutual information: strict lower bounds (bit/complex use).}\label{tab:receiver}
\centering\small\setlength{\tabcolsep}{3pt}
\begin{tabular}{rccr}\toprule
\(A\)&\(M^2\) vs.\ \(N^2\)&Pair masses (\(\times10^{-3}\))&Lower bound\\\midrule
3.0 &64 vs.\ 16&271, 37, 1, 691&0.01519\\
3.9 &16 vs.\ 64&420, 580&0.0001374\\
5.5 &64 vs.\ 16&108, 396, 1, 495&0.02594\\\bottomrule
\end{tabular}
\end{table}
The pair masses run from inner to outer. In increasing coordinate order the 8-PAM labels are \((0,1,2,4,6,5,3,7)\) at \(3.0\) and \((0,1,2,3,6,7,4,5)\) at \(5.5\); the middle row uses Gray 4-PAM.

On \([2.6,3.3]\) keep the 8-PAM labels from \(A=3.0\). Use masses \((225,56,4,715)/1000\) through 2.80, \((271,37,1,691)/1000\) through 3.15, then \((296,26,0,678)/1000\). The strict lower bounds on \(2(B_8-S_4)\) are \(0.00363,0.00726,0.00044\) bit per complex use, respectively. Either row works at a switch. On the 20, 35 and 15 cells subtract the two chord penalties, \(3(\Delta s)^2/16\) for raw BMD and \((\Delta s)^2/16\) for optimized MI, from the smaller endpoint advantage in nats per axis and multiply by \(2/\ln2\).

On the 16-QAM lead interval, retain 8-PAM on each axis with labels \((0,1,2,3,6,7,4,5)\) and pair masses \((113,322,11,554)/1000\). Against optimized 16-QAM symbol MI, \(D=2(S_4-B_8)<0.021517\) bit per complex use at \(A=3.9\) and \(D<0.0273\) on \([3.689,4.123]\). This law exceeds an illustrative 0.022-bit budget on \([3.689,3.875]\) and meets it on \([3.876,4.123]\); the gap is unresolved. To lower-bound \(D\), we use the same feasible 4-PAM distribution at both ends of each cell. The raw 8-PAM bit-metric rate stays positive on all 133 cells, so clipping it at zero does not affect either bound.

\subsection{One bit-metric grid across the full menu}
At \(A=2.01\), changing the probabilities and labels on 64-QAM gains \(0.07808535\)--\(0.07808536\) bit per complex use for one specified pair. A floating-point search proposed the 18-row schedule (seven labelings; magnitude probabilities in steps of \(1/1000\)). We certified the frozen rows, used on both axes at equal known peaks; supplement Sec.~S3 lists them and defines the comparison library.

Let \(B\) be the scheduled complex BMD rate, \(L\) the best of 52 fixed labeled product modes (1 QPSK, 14 16-QAM, 37 64-QAM), and \(S=2\max(S_2,S_4,S_8)\) the optimized symbol mutual information. Every library member is available throughout \([1,6.4]\), including every scheduled row. In bits per complex use,
\[
   0\le L-B<0.02374,\qquad 0\le S-B<0.05139 .
\]
We certify endpoint differences plus curvature allowances on 439 closed cells; either row qualifies at a switch. The first bound is library-specific. The second bounds even untested BMD designs, whose rates cannot exceed \(S\).
\begin{corollary}[Gain from switching grids under bit-metric decoding]\label{cor:bmdswitch}
On \(1\le A\le6.4\), adding QPSK and 16-QAM to a 64-QAM transmitter increases the optimized product-input BMD rate by less than \(0.02664\) bit per complex use when each grid may choose its own axis laws and labels.
\end{corollary}
\begin{IEEEproof}
64-QAM reproduces QPSK on its corners with one varying bit per axis. The 16-QAM rival is bounded by its maximum symbol mutual information \(2S_4\); \(B\) is feasible on 64-QAM. On the same cells, \([2S_4-B]_+<0.02664\). This bounds the gain from switching, not the loss of the stored table to other 64-QAM designs.
\end{IEEEproof}

\subsection{Peak SNR at a fixed rate}
Table~\ref{tab:fixedrate} reports \(20\log_{10}(a_{64}/\min_F a_F)\), where \(a_F\) is the first amplitude attaining the target on grid \(F\). The 64-QAM corners reproduce QPSK. At rates 2 and 2.5 a feasible 64-QAM BMD law passes before any 16-QAM law can, even under symbol decoding (at 2.5, the former passes at 2.947 and the latter fails at 2.972). Gaussian degradation orders fixed-law rates, so the optimized penalty is zero for each receiver, not necessarily at the same absolute SNR.

\begin{table}[t]\centering\small\setlength{\tabcolsep}{3.5pt}
\caption{Peak SNR (dB). Top: excess of optimized 64-QAM over the optimal three-format menu at each target rate (bits per complex use). Bottom: at rate 2.5, the first two rows use the theoretical menu; the last two report observed BLER thresholds and the gap to the selector among tested coded implementations. The rows are not additive.}\label{tab:fixedrate}
\begin{tabular}{@{}lcc@{}}\toprule
Rate & Optimized MI & Optimized BMD\\\midrule
2 &0&0\\
2.5 &0&0\\
3 &[0.0062, 0.0063]&[0.0044, 0.0778]\\\midrule
\multicolumn{2}{l}{At rate 2.5} & Peak SNR (dB)\\\midrule
\multicolumn{2}{l}{Optimized MI or BMD vs.\ menu} & 0 excess\\
\multicolumn{2}{l}{18-row vs.\ optimized BMD menu} & \([0.0013,0.0648]\) excess\\
\multicolumn{2}{l}{Native 64, observed BLER} & \(13.50\to12.60\) absolute\\
\multicolumn{2}{l}{Retuned 64 vs.\ tested selector} & 0.50 above 12.10\\\bottomrule
\end{tabular}
\end{table}

A finite library cannot exclude an untested labeling. The following converse tests the entire axis alphabet.\par
\begin{proposition}[All-labeling BMD exclusion]\label{pr:alllabels}
Fix an axis alphabet, a positive target \(t\) in nats, and a reference output \(Q\). For the conditional channel law \(W_x\), set \(d_x=D(W_x\Vert Q)\), \(U=\max_x d_x\). Consider all laws \(p\) with \(D(f_p\Vert Q)\le U-t\) and \(\sum_xp_x(U-d_x)\le U-t\). If their mean conditional bit total correlation exceeds \(U-t\) for every bijective labeling, no input on this alphabet meets the BMD target.
\end{proposition}
\begin{IEEEproof}
Raw BMD is \(I-\mathbb E\,\mathrm{TC}(B\mid Y)\), and \(I+D(f_p\Vert Q)=\sum_x p_xd_x\). For one bit versus the rest, let \(S_{ij}=\sqrt{P(i,j\mid y)}\). Jensen's inequality and the product-law Bhattacharyya bound give \(\mathrm{TC}\ge -\log\sigma_1(S)^2\). Since \(\|S\|_F=1\), this exceeds or equals \(\sigma_1^2\sigma_2^2=\det(SS^\top)\), the sum of squared two-column minors. Integrate their lower bounds over output bins before minimizing over labelings.
\end{IEEEproof}
At \(A=3.86825\), for \(t=1.5\ln2\) nat/axis, the mass constraints and all \(7!\) labelings modulo common XOR give a lower bound exceeding \(0.0003731575\) nat/axis against an allowance below \(0.000365530\). A 16-QAM witness already passes at \(3.866263\): the positive BMD entry at rate 3 is not just a finite-library ordering. Section~S5 of the technical supplement details the mass constraints and output-bin tests.

Each coded arm carries 810 payload bits in 324 complex uses. Retuning only the 64-QAM probabilities (same rate-\(2/3\) LDPC mother, label, allocation and decoder rule) lowers the first tested SNR with observed BLER at most 1\% by 0.90~dB (simultaneous 95\% CI: \(0.80\)--\(0.90\)). At equal peak \(A\), mean energies per axis are \(0.58629A^2\) before and \(0.62759A^2\) after retuning. At 12.60~dB the simultaneous BLER upper limit still exceeds 1\%. Retuned 64-QAM needs 0.50~dB more than the selector's tested shaped 16-QAM arm (simultaneous 95\% CI: \(0.50\)--\(0.55\)); their native mothers have 1944 and 1296 bits, respectively. Single-use BMD ranks the two 64-QAM laws oppositely (retuned threshold 0.0245~dB higher). A finite-matcher diagnostic~\cite{finitepas} predicts a 0.846-dB saving but overpredicts the payload-reallocation effect. Neither law is claimed optimal; see supplement Sec.~S6 for controls and fixed-SNR checks.

\section{Conclusion}
At equal peaks, retaining 64-QAM within the \(0.002\)-bit symbol-information budget takes 13 fixed laws with exact lookup but 14 with peak-SNR errors up to \(0.02795\) dB. Once that uncertainty is present, common \(1/256\) magnitude quantization costs no extra row. Online shaping still misses a \(0.001\)-bit budget at \(A=3.9\). The support-displacement loss is at most quadratic when endpoints stay fixed. At fixed rates, the optimized 64-QAM threshold matches the menu at 2 and 2.5 bits per complex use but not at 3. For finite codes, retuning probabilities and switching grids answer different questions: a lower information-rate threshold need not give lower BLER.

\section*{Code and Data Availability}
The Supplementary Material at the end of this preprint gives integration and geometric bounds (S1--S2), the BMD schedule and budget checks (S3--S4), fixed-rate and coded comparisons (S5--S6), the table-size witnesses (S7), and coded lookup with simulated errors (S8). The verification package with the tables, bounds, frame records, and replay instructions is available from the corresponding author upon request. The earlier archive~\cite{archive} supplies the support certificates and local coefficients.

\clearpage
\onecolumn
\setcounter{section}{0}\setcounter{figure}{0}\setcounter{table}{0}
\renewcommand{\thesection}{S\arabic{section}}
\renewcommand{\thefigure}{S\arabic{figure}}
\renewcommand{\thetable}{S\arabic{table}}
\begin{center}
{\LARGE Supplementary Material}\\[4pt]
{\large Technical Supplement: When Does One Shaped Grid Suffice?}
\end{center}
\vspace{0.5\baselineskip}

\section{Checking the high-amplitude comparison}
A square product has twice the real mutual information. All differences in this section are in bits per complex use unless stated otherwise. The reference output for a symbol-menu upper bound is a rational mixture suggested by floating-point optimization on the competing grid. For an unrestricted upper bound the reference uses 64-PAM; its input support is not a restriction on the dual maximization. The 256-QAM lower bound uses a feasible 16-PAM probability vector chosen at the cell midpoint and frozen at both ends. No Blahut--Arimoto approximation to capacity enters the inequalities.

For a reference input supported in \([-B,B]\), write \(M(y)=\mathbb{E}\exp(yX-X^2/2)\). In the high-range calculation \(B=18\), \(d=1/14\), \(h=1/64\), \(T=32\) and \(v=T-B\). For every \(|x|\le B\) add the following symmetric error ball to the conditional divergence:
\[
 \frac{2e^{d^2/2}\{B(B+1)+B^2/2-\log\cos(Bd)+Bd\}}
      {e^{2\pi d/h}-1}
 +2\phi(v)\{B+3B^2/(2v)\}.
\]
This is the strip and omitted-lattice integral bound from the main text. The spatial samples of \(d_Q(x)=x^2/2-\mathbb{E}\log M(x+Z)\) use the convolution of the same two truncated arrays as the direct sum. The physical test mesh has spacing at most \(h\), including a possibly shorter final cell ending at \(A\).

To tighten the spatial interpolation, put \(L=\log M\). Under the posterior tilt, \(L''(y)=\mathrm{Var}(X\mid y)\). For a displacement \(\eta\) the density ratio of the two posterior laws is between \(e^{-2A|\eta|}\) and \(e^{2A|\eta|}\). Applying this to \(\inf_c\mathbb{E}(X-c)^2\) gives the same ratio bound for their variances. The centered second difference of \(L\) at \(jh\), divided by \(h^2\), is an average of \(L''\) with a triangular kernel supported within \(h\). At a point within \(h/2\) of the center, the variance is therefore bounded by \(e^{3Ah}\) times this second difference. Take the largest of these bounds over the mesh, including the center by symmetry. Outside \(|y|\le T-2h\) use \(A^2\) and the Gaussian tail \(2\phi(T-2h-A)/(T-2h-A)\). If \(V\) bounds the resulting expected variance, then \(d_Q''(x)\ge 1-V\); the upper chord penalty is \((V-1)_+h^2/8\). This controls arbitrary input coordinates between mesh points.

For interpolation in \(s=A^2\), conditional least squares gives
\[
 \mathbb E[\operatorname{Var}(U\mid Y)^2]\le
 \mathbb E[(U-Y/\sqrt{s})^4]=3/s^2 .
\]
This multiplies the original chord penalty by \(\min(1,3/s^2)\) with \(s\) evaluated at the left endpoint. In two real dimensions use \(\mathrm{tr}(K^2)\le(\mathrm{tr}K)^2\) for posterior covariance \(K\) and \(\mathbb E\|Z\|^4=8\). The same scalar estimate applies to each conditional bit subchannel; for three bits the two nonpositive curvature sums in the raw bit-metric rate each have magnitude at most three times the scalar bound.

\paragraph*{Disk endpoint quadrature at moderate peaks}
For the radial divergence integral in the main text, the integrand contains \(I_0(tx)\log M(t)\) with \(M(t)=\sum_j p_j e^{-r_j^2/2} I_0(r_jt)\).
We use 20-node Gauss--Legendre quadrature on 64 panels of length \(1/4\) on \([0,16]\). Here are explicit errors for reproducing this second integration method. On a disk of radius \(3/8\) about a panel center, each angular exponential has phase in \([-3B/8,3B/8]\), \(B=4.1\), so \(M\) stays in the right half-plane. The integrand has modulus below \(1600\): use \(|I_0(tx)|\le e^{x|\Re t|}\), \(|t|\le16+3/8\), and the preceding strip bound on \(\log M\) with \(d=3/8\). The degree-39 Taylor remainder on a panel is then at most \(1600(1/3)^{40}/(1-1/3)\). Positivity of the quadrature weights and polynomial exactness bound the error over all panels by \(32\) times this remainder.

For \(v=16-B\) the omitted integral is bounded by
\[
 (1+B/v)\{B(1+B/v)+B^2/(2v)\}
 (v+1/v)e^{-v^2/2}.
\]
Indeed \(t\le(1+B/v)(t-B)\) in the tail, and the Gaussian second-moment tail is at most \((v+1/v)e^{-v^2/2}\). To reuse the quadrature moments across test radii, truncate the series of \(I_0(tx)\) after index 120. At the quadrature nodes the added error is bounded by \(30000 H^{121}/((121!)^2(1-H/122^2))\), \(H=(16B/2)^2\): the series remainder is geometric after its first omitted term, and the positive weights applied to \(t|\log M(t)|\) sum to less than \(30000\). The three errors total less than \(6.32\times10^{-15}\) nat. As in the scalar calculation the finite sums use ball arithmetic.

\section{Moving optimal support and optimizing ring masses}
The displacement bound in the paper retains the original probabilities. It is local in the support coordinates, not a high-SNR formula in grid spacing alone. The endpoint-preserving condition matters: an endpoint generally does not have zero first derivative. For the earlier globally optimal four-point branch, the \href{https://doi.org/10.5281/zenodo.24641857}{version 1.1.0 radius boxes} on \([3.014,3.016]\) and \([3.020,3.022]\) bound the displacement to the 8-PAM inner coordinate. With \(v_x=A^2\) and the inner-pair probability bounded simply by one, the resulting complex capacity gaps are below \(0.00117\) and \(0.00070\). The geometric tests in this section use that earlier branch certificate; the direct capacity comparisons do not. For a reference input that is not capacity-achieving, the same argument bounds its loss in nats by \(-\mathbb E[d'_P(X)\delta_X]+\mathbb E[v_X\delta_X^2]/2\), where \(d_P\) uses its own output. The first-order term need not vanish on a discrete grid. Thus the geometric estimate does not by itself prove the entire high-amplitude menu bound.

\begin{figure}[htbp]\centering
\includegraphics[width=.92\linewidth]{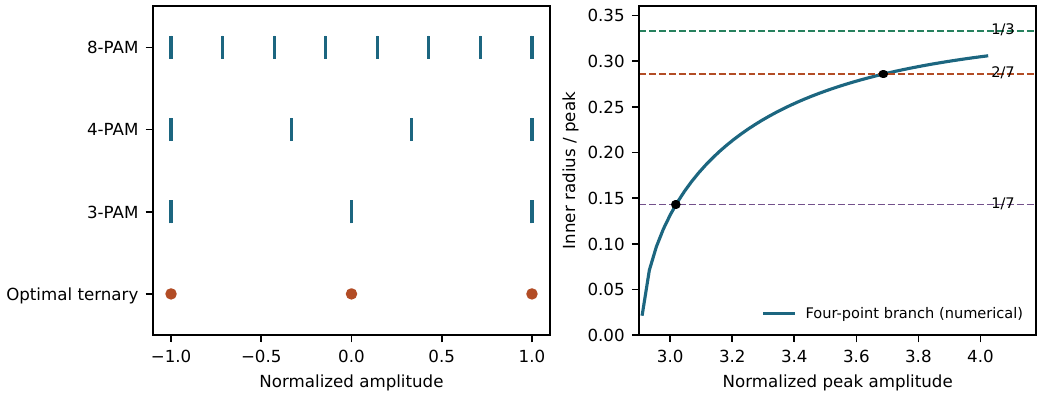}
\caption{Support geometry used in the displacement example. The inner-radius trace is numerical. The two short brackets use the earlier global-branch certificate; the \(2/7\) midpoint does not certify a rate tie.}
\end{figure}

\paragraph*{A local variance test}
On a scalar four-point cell let \(\mu\) be the inner-pair mass, \(r\) its radius, and \(g\) the chosen 8-PAM coordinate. Keeping both peaks fixed in the displacement proposition gives a complex capacity-gap upper bound \(\mu V|r-g|^2/\ln2\), where \(V\) bounds \(\mathbb E_Z\mathrm{Var}(X\mid Y=t+Z)\) for the whole segment from \(r\) to \(g\). We use the archived joint boxes for \(\mu,r^2,A\), not a fitted optimal law. For \(y=t+z\) put \(w_i=p_i\exp(x_i y-x_i^2/2)\). The posterior variance equals \(\sum_{i<j}w_iw_j(x_i-x_j)^2/(\sum_iw_i)^2\). On each Gaussian noise bin of width \(1/32\) inside \([-8,8]\), integrate a uniform interval upper bound with the bin's Gaussian mass; bound either tail by the cell's maximum \(A^2\) times its probability. We may always cap the bin bound by \(A^2\).

\begin{figure}[htbp]\centering
\includegraphics[width=.96\linewidth]{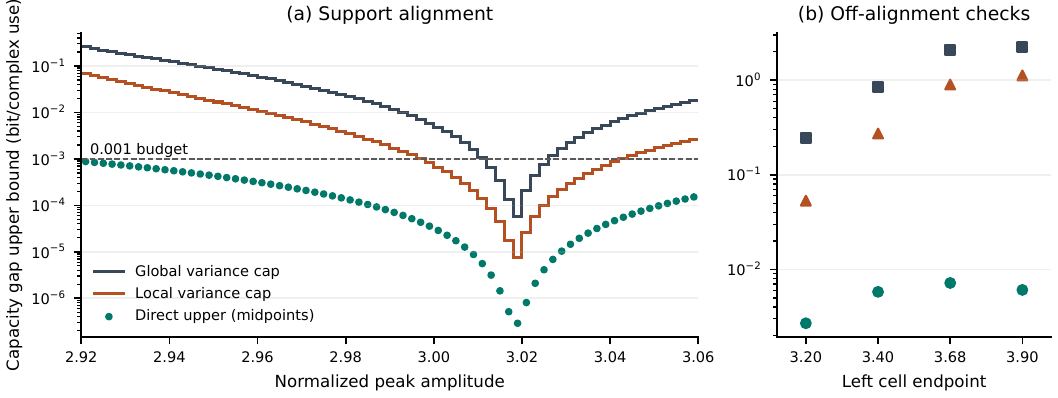}
\caption{Geometric upper bounds on closed cells (gray: \(A^2\); orange: local posterior variance) and direct upper bounds at their midpoints (green). Panel (b) uses the first archived cell of each indicated off-alignment block. All values are bits per complex use, for the same unrestricted-capacity comparison.}\label{fig:localvar}
\end{figure}

Figure~\ref{fig:localvar} compares this prediction with an independent direct computation of \(2(C-S_8)\), not a difference between menu entries. At each midpoint a feasible four-point law and a reference-output divergence maximum over the full peak interval bracket \(C\); a feasible 8-PAM law and a maximum over its eight symbols bracket \(S_8\). Floating candidate selection does not enter either acceptance test. Across all 70 cells of \([2.92,3.06]\), the local test certifies the 0.001-bit budget on 22 consecutive cells \([2.998,3.042]\), versus seven with \(V=A^2\) and the same mass boxes. All 70 direct midpoint upper bounds are below budget; these point tests do not extend between midpoints. On the four off-alignment controls the local bounds remain loose: at the cell starting at \(A=3.4\) the computed upper bound is 0.2732 bit (rounded up) while the midpoint gap is below 0.00580. The displacement test can certify retention near matching support, but failure of the test does not imply a need to switch.

On a disk write \(w_j,r_j,m_j\) for a ring's mass, physical radius and number of equally spaced phases. For any feasible mass vector the continuous-ring rate minus \(\sum_j w_j\log(1+\chi_j^2)\) lower-bounds the finite-phase rate in nats: angular averaging gives the output divergence identity and joint convexity bounds the mixture divergence by the mass-weighted single-ring divergences. For an upper bound choose a radial reference, independent of angle, and maximize its conditional divergence over all the allowed radii. Both bounds allow arbitrary fixed relative rotations. For each cell use the same feasible normalized law at both endpoints, but allow the upper reference to vary. A bound against the retained format itself is zero, not its primal--dual gap.

For \(A>4\) the radial integration domain is \([0,20]\), with 160 panels of length \(1/8\) and 20 Gauss--Legendre nodes per panel. With \(B=8\), the log mixture remains analytic on the disk of radius \(d=3/16\) about the panel center, since \(Bd<\pi/2\). Including \(e^{-x^2/2}\), the integrand on that disk has modulus at most
\[
 (20+d)e^{d^2/2}\{B(20+d)+B^2/2-\log\cos(Bd)+Bd\}<5000 .
\]
The quadrature error is bounded by \(2\cdot20\cdot5000(1/3)^{40}/(1-1/3)\). Add the radial tail bound from the paper with \(v=20-B\). For the Bessel power series retain indices \(0,\ldots,260\), with \(X=(20B/2)^2\); the added absolute error is at most \(10^5X^{261}/((261!)^2(1-X/262^2))\). Indeed the quadrature weights applied to \(t|\log M(t)|\) sum to at most \(20^2(20B+B^2/2)<10^5\). For the Pearson integral use 2048 panels through radius 16 and its own tail estimate with \(v=16-r\). At larger radii the final harmonic is a multiple of \(m\) at least \(\max(48,16r)\), so the Bessel series ratio bound is strictly below one. Rounding a radius upwards for a phase penalty is safe by Gaussian degradation of the finite and continuous output laws.

For the fixed-rotation counterexample, each phase is \((2j+1)\pi/m\). At \(A=4.2\) use rational reference ring masses \((0.16908,0.83092)\) and \((0.09325,0.07879,0.82796)\). For either format the mean divergence across the \(m\) phases of a ring is its contribution per unit mass. The maximum ring mean bounds the ring-optimized rate from above, while the reference-weighted sum bounds it from below. We evaluate both endpoints by direct tensor trapezoidal integration of the two-dimensional finite Gaussian mixture on \([-14,14]^2\) with spacing \(1/12\). With \(B=4.2,T=14,h=1/12,d=1/4,v=T-B\), take the one-dimensional strip and tail expression in Sec.~S1, adding \(BT\) inside the braces of the strip bound and \(BT/v\) inside the braces of the tail bound. Three times the result is below \(3.68\times10^{-6}\) nat per divergence. Indeed, with the other coordinate fixed at \(u\), its contribution in these bounds is linear in \(|u|\); in the first integration \(\mathbb E|u|\le B+1<T\), and in the second sum \(|u|\le T\). The total one-dimensional lattice weight of a shifted Gaussian is at most \(1+h\sup\phi<2\) by unimodality. The two successive error contributions thus have multipliers at most 1 and 2. This computation uses neither the radial approximation nor a floating optimum.
\section{Selecting and certifying a bit-metric schedule}
The following BMD diagnostic uses specified input laws, not the robust MI schedule. As a diagnostic, at \(A=2.01\) compare magnitude masses \((112,87,45,756)/1000\) and labels \(01246537\) with \((28,0,0,228)/256\) and labels \(04612573\). Label digits follow increasing real coordinate; masses run from the innermost pair to the outermost, with equiprobable signs. Independent copies run on the two axes. Their respective BMD rates lie in \([1.806378680320,1.806378680321]\) and \([1.884464037521,1.884464037522]\) bits per complex use. Direct subtraction before outward rounding encloses the gain in \([0.078085357201,0.078085357202]\). Both masses and labels change. The deployed second row instead gains between 0.080905624999 and 0.080905625000 bit over the same incumbent. Absence of a labeling-only comparison here precludes attributing the gain to the label alone.

At 55 amplitudes spaced by 0.1 we scored labeling classes for candidate masses, locally refined selected masses and quantized to thousandths. Complementing or permuting bit positions preserves the rate; the eight-point alphabet has 840 classes under these operations. We considered all classes at a tested mass vector, not all mass vectors. A scan at spacing \(1/40\) selected a law, labeling and next switch against candidate modes of the same order. This floating-point stage proposed the rows below; it neither sets the reported error bounds nor minimizes the row count.

\begin{center}
\small\captionof{table}{Deployable 64-QAM BMD schedule; label IDs are decoded below.}
\begin{tabular}{lrrrrc}\toprule
Amplitude interval & \multicolumn{4}{c}{Magnitude counts (sum 1000)} & Label ID\\\midrule
1--1.825&0 & 0 & 0 & 1000&1\\
1.825--2.3&129 & 0 & 0 & 871&2\\
2.3--2.325&136 & 0 & 0 & 864&2\\
2.325--2.475&178 & 73 & 12 & 737&3\\
2.475--2.575&198 & 66 & 8 & 728&3\\
2.575--2.675&216 & 60 & 5 & 719&3\\
2.675--2.8&232 & 53 & 3 & 712&3\\
2.8--3&259 & 42 & 2 & 697&3\\
3--3.25&281 & 32 & 1 & 686&3\\
3.25--3.525&306 & 21 & 0 & 673&3\\
3.525--3.65&319 & 0 & 29 & 652&4\\
3.65--3.85&114 & 305 & 16 & 565&5\\
3.85--4.175&112 & 330 & 10 & 548&5\\
4.175--4.525&108 & 352 & 6 & 534&5\\
4.525--5.025&105 & 379 & 3 & 513&5\\
5.025--5.625&174 & 318 & 3 & 505&6\\
5.625--6.15&184 & 330 & 1 & 485&6\\
6.15--6.4&220 & 219 & 169 & 392&7\\
\bottomrule\end{tabular}
\end{center}
The label strings for IDs 1 through 7 are \(01235674\), \(01324576\), \(01246537\), \(01245367\), \(01236745\), \(01237654\), \(01326754\), respectively. The receiver uses the same row as the transmitter. Both rows qualify at a shared endpoint; this is not a guarantee for a noisy amplitude estimate.

The comparison library contains one QPSK, 14 16-QAM and 37 64-QAM entries, each with a fixed probability vector and labeling. All 52 entries are available at every amplitude. With \(s=A^2\), on \([a,b]\) in amplitude write \(h=(b^2-a^2)^2\min(1,3/a^4)/16\). The curvature estimate applies also after conditioning on a bit: a raw \(k\)-bit rate lies within \(kh\) of its chord in nats per real use. For a rival and the scheduled three-bit law, add \((k+3)h\) to the larger endpoint difference. For the optimized symbol menu use endpoint dual bounds and add \(4h\). This last step bounds each fixed-law chord by the chord between optimized upper endpoints before taking the supremum. Clipping negative raw rates is safe since \([u]_+-[v]_+\le\max(0,u-v)\). Multiply by \(2/\ln 2\) once for bits per complex use.

Across 439 closed cells the worst scheduled deficit is between 0.02360 and 0.02374 bit per complex use against the fixed library, and between 0.05134 and 0.05139 against symbol MI. Specific feasible endpoint comparisons supply the lower bounds on these suprema. Allowing arbitrary BMD laws and labels on QPSK and 16-QAM, but only the 37 library modes on 64-QAM, gives an upper bound of 0.02664: the lower-order rivals cannot exceed their symbol ceiling \(2S_4\). For a different comparison, let \(B_m^*\) denote the supremum of the product BMD rate on \(m\)-QAM (QPSK for \(m=4\)) over laws and labels. Then
\[
 0\le\max(B_4^*,B_{16}^*,B_{64}^*)-B_{64}^*
 \le [2S_4-B]_+ <0.02664 ,
\]
where \(B\) is the scheduled complex rate. The optimized 64-QAM term cancels, \(B_{64}^*\ge B\), and the other formats cannot exceed \(2S_4\). This bounds the gain from switching optimized grids, not the scheduled deficit to arbitrary 64-QAM or the loss of a finite code.

The \(0.02374\) bound need not hold outside the library. At \(A=2.32\) (row 3), use independent axes with normalized coordinates \((-1,-1/7,1)\) of probabilities \((0.38,0.21,0.41)\). This law has zero mean but is not sign-symmetric. With labels \(02415673\) in increasing 8-PAM coordinate order, its BMD gain over the deployed row is in \([0.032245393615,0.032245393616]\) bit per complex use. Mixing each axis law with a fraction \(10^{-4}\) of uniform 8-PAM activates all 64 points and still gains more than \(0.03217\). Both comparisons change the input on the retained grid, not the grid itself.

\section{Scalar and radial budget checks}
\begin{figure*}[htbp]
\centering\includegraphics[width=.92\textwidth]{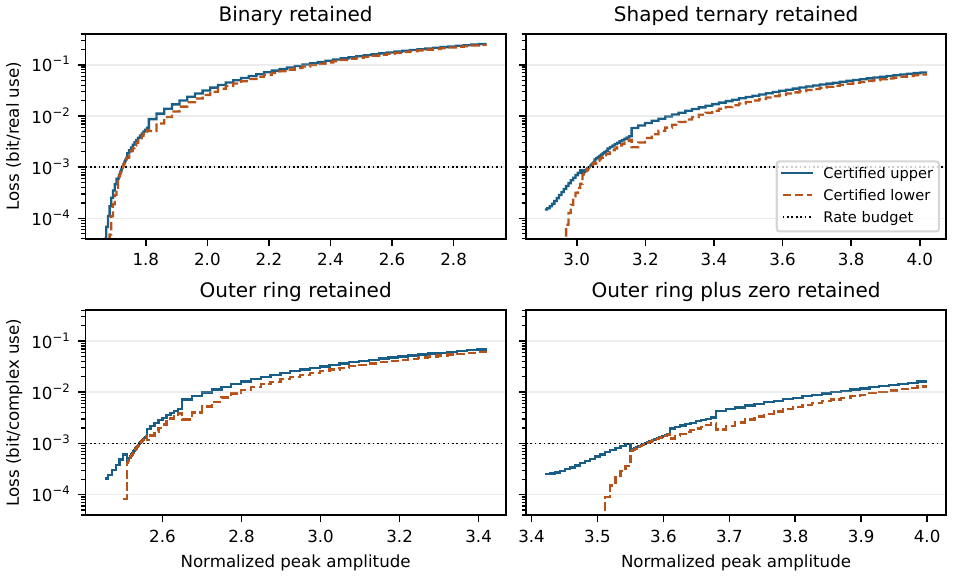}
\caption{Certified loss bounds on closed amplitude cells. Top: scalar binary and optimized ternary inputs. Bottom: complex-baseband uniform outer ring and outer ring with optimized mass at zero. The dotted line is the budget per real use (top) or per complex use (bottom). Zero lower bounds are omitted on the logarithmic scale.}\label{fig:env}
\end{figure*}

Figure~\ref{fig:env} shows the interval bounds; Table~\ref{tab:pam} gives separate point checks. The verification package also includes the full PAM rate-difference and capacity-loss plot. Each tick below is \(10^{-12}\) bit per real use for scalar comparisons and per complex use for disk comparisons. In (largest safe upper, smallest over-budget lower) order, the scalar binary and ternary pairs are \((972458014,1003696143)\) and \((999617311,1001053507)\); the disk outer-ring and ring-plus-zero pairs are \((979562781,1017029722)\) and \((993810889,1009741754)\). For optimized equispaced 4-PAM minus 3-PAM the opposite-side extrema are \(-2964164\) and \(2868314\) ticks; the smallest lower bound on the 4-PAM capacity gap is \(1638691173\) ticks.
\begin{table}[htbp]
\caption{Rates certified here (bit/real use, five decimals). For the same amplitudes, Table~II of the \href{https://arxiv.org/abs/2611.41093v1}{earlier support-transition preprint} reported floating-point shaped 3-PAM rates and capacity intervals for the optimized four-point geometry.}\label{tab:pam}\centering\small
\setlength{\tabcolsep}{3pt}\begin{tabular}{lrrr}\toprule
Input & \(A=3.0\)& \(A=3.2\)& \(A=3.5\)\\\midrule
Uniform 3-PAM &1.26488&1.31839&1.38607\\
Shaped 3-PAM &1.27103&1.32239&1.38813\\
Uniform 4-PAM &1.21941&1.28716&1.38192\\
Shaped equispaced 4-PAM &1.25843&1.31828&1.40384\\
Shaped four-point geometry &1.27154&1.32754&1.40908\\\bottomrule
\end{tabular}
\end{table}
\subsection{A simultaneous average-power limit}
A fixed normalized energy limit \(\E U^2\le\rho\) leaves the family unchanged as \(s=A^2\) varies. The dual bound in nats becomes
\[
 V(s)\le\max_u\{d_Q(Au)-\eta u^2\}+\eta\rho,\qquad\eta\ge0.
\]
For unrestricted capacity the spatial correction on a normalized cell of width \(w\) is \([A^2(A^2-1)+2\eta]_+w^2/8\); for a prescribed alphabet only its points need be tested. All lower laws meet the energy limit by exact rational inequalities. At \(\rho=1/2\) the shaped equispaced 4-PAM gap is between \(0.00208\) and \(0.00267\) bit/real use throughout \([4,4.004]\), and between \(0.0858\) and \(0.1055\) throughout \([6,6.025]\). Both the transmitter and the reference capacity obey both constraints.
\FloatBarrier
\section{Peak-SNR thresholds at fixed information rates}
For a format \(F\) and target \(r\), let \(a_F(r)\) be the first amplitude in \([1,6.4]\) at which its rate reaches \(r\). The extra peak SNR required to retain 64-QAM is \(20\log_{10}(a_{64}/\min_F a_F)\) dB. We compare symbol mutual information (MI) and matched bit-metric decoding (BMD) separately. Each optimized grid may use its own product law and, for BMD, its own bijective axis labels; the laws need not be sign symmetric. A distinct transmitter uses the stored probabilities and labels of the 18-row schedule. Its laws and labels are separate from the symbol-MI schedules.

\begin{center}\small\captionof{table}{Peak-SNR excess (dB) of the stored 18-row schedule over the optimized three-format menu, by receiver.}
\begin{tabular}{rcc}\toprule
Target (bit/complex use) & Symbol MI & BMD\\\midrule
2   & [0.0606, 0.0608] & [0.1027, 0.1155]\\
2.5 & [0.0222, 0.0223] & [0.0013, 0.0648]\\
3   & [0.0739, 0.0740] & [0.0896, 0.0963]\\\bottomrule
\end{tabular}
\end{center}
These are deterministic outward enclosures, not confidence intervals. Table~V of the main paper gives the optimized-grid excesses. Against the smaller 52-mode library, the stored BMD schedule instead has exactly zero excess at rate 2.5.

\paragraph*{Why equality holds at 2.5}
For a fixed law, MI and matched BMD are nondecreasing with amplitude: Gaussian degradation increases each bit's conditional entropy as SNR decreases. Outward-rounded integration gives a 64-QAM BMD witness passing at \(A=2.946973\); even the maximum 16-QAM symbol mutual information is below the target at \(A=2.972370\), by the maximum-conditional-divergence upper bound. The same witness also passes for MI, and BMD never exceeds MI. QPSK cannot achieve 2.5. Thus 64-QAM reaches each target first without requiring the exact BMD optimizer. For the stored table the verifier tests both one-sided laws at each switch and the two endpoints of every closed row. It does not extend fixed-law monotonicity across switches.

\paragraph*{Why the sign changes at 3}
A 16-QAM BMD witness passes by \(A=3.866263\). For a candidate 64-QAM law to pass at \(3.86825\), both its output divergence from a reference law and its conditional bit total correlation must be small. The divergence bound restricts its eight masses. For each labeling and output bin, squared minors of the square-root posterior matrix give a lower bound on conditional bit dependence. Summing the bounds and minimizing over the \(7!\) labelings modulo a common XOR gives a lower bound exceeding \(0.0003731575\) nat/axis, above the \(0.000365529885\) allowance. This excludes every axis law and labeling at that amplitude, not only the finite library. The verification package includes the witnesses, mass bounds, bin integrals and an independent quadrature check. These information-rate bounds do not predict a finite-code BLER threshold.

\section{Controlled finite-code comparisons at net rate 2.5}
The reference and retuned 64-QAM arms use the same 1944-bit rate-\(2/3\) LDPC mother code and the same axis labeling \((0,1,2,3,6,7,4,5)\) in order of increasing coordinate throughout the scan. The reference and retuned magnitude probabilities (inner to outer) are \((105,379,3,513)/1000\) and \((68,374,1,557)/1000\). The latter was chosen by sharpening the reference subject to finite matcher feasibility, without using BLER. Only the law changes; the receiver uses the matching prior in both arms. Average energies are not matched (\(0.58629A^2\) and \(0.62759A^2\) per axis). With this common mother code, retuning lowers the observed 64-QAM BLER threshold by 0.90~dB even though the ideal BMD threshold for these same labeled laws rises by about 0.0245~dB. The residual 0.50-dB excess compares retuned 64-QAM with the tested selector's shaped 16-QAM arm. Both carry 810 payload bits in 324 complex uses, but their native mother codes have different lengths: 1944 bits for 64-QAM and 1296 bits for 16-QAM.

\paragraph*{Common-mother controls}
The 1944-bit native \(2/3\) mother has no free systematic signs: all 1296 systematic positions carry amplitude bits. For the allocation contrast we use two further blocks, one per mother below. Within each block all arms use the same 1944-bit parity-check matrix, reflected Gray axis label (restricted for 16-QAM), matched metric rule and 24-iteration decoder. At each fixed law the allocation test moves 162 of the 810 payload bits from the matcher to systematic signs, leaving 648 matcher bits and the same total payload. The 16-QAM arm shortens 648 systematic positions, keeps every parity bit, and uses the physical levels \(\{-A,-A/3,A/3,A\}\); its effective code differs from unshortened 64-QAM. At \(3/4\), a shaped 16-QAM matcher can carry at most \(643+162=805<810\) bits including signs, so the feasible 16-QAM arm uses uniform bypass. Both shaped and uniform 16-QAM were tested at \(5/6\). Both selectors can also use uniform 64-QAM.

\begin{center}\small\captionof{table}{Common-mother controls at rate 2.5: differences and simultaneous 95\% intervals (dB).}
\begin{tabular}{lcc}\toprule
Peak-SNR difference (dB) & Shared \(3/4\) & Shared \(5/6\)\\\midrule
Retuned minus reference, 810 matcher bits & \(-0.45\) [\(-0.50,-0.40\)] & \(-0.55\) [\(-0.60,-0.45\)]\\
Move 162 bits to signs, reference law & \(+0.10\) [0.05, 0.15] & \(+0.10\) [0.05, 0.15]\\
Move 162 bits to signs, retuned law & \(+0.05\) [0.05, 0.15] & \(+0.10\) [0.00, 0.15]\\
Best tested 64 minus selector & 4.20 [4.15, 4.55] & 4.15 [4.15, 4.30]\\\bottomrule
\end{tabular}
\end{center}
The last row describes these two constrained implementations (including shortening on 16-QAM), not an intrinsic format difference. Brackets are simultaneous 95\% confidence intervals; negative values denote a lower required peak SNR. Moving bits from the matcher to systematic signs at fixed probabilities did not improve any point estimate; one interval includes zero. Both distribution-by-allocation interaction intervals include zero. The winning 64-QAM and selector settings were 15.85 versus 11.65~dB at \(3/4\) and 17.25 versus 13.10~dB at \(5/6\). The 17.25-dB point is outside the information-rate study's domain. These differences are specific to the tested implementations.

\paragraph*{Inference}
Independent pilots set a common SNR grid for all arms in each experiment. The native and \(5/6\) arms used 84 settings; the \(3/4\) extension, specified after the first pilot but before its own noisy trials, used 65. Across 3,679,872 confirmation frames, exact binomial limits allocate 0.025 family error to each experiment and account for all arms, settings, five possible looks and both tails. Projection onto each first tested 1\% threshold and then onto differences gives at least 95\% simultaneous coverage, including selection of the best tested arm. No interpolation, monotone BLER, or matching of average energy is assumed.

\paragraph*{A diagnostic for the two interventions}
For the magnitude law \(P\), a 648-use matcher carrying \(k\) bits selects only \(2^k\) sequences per public type. The used matcher rate is \(k/648\), not the type's maximal rate. The public permutation preserves the coordinate marginal; the iterative decoder uses the matched bit priors but does not enforce the unused-rank constraints. Thus the issue is block dependence and finite payload, not an incorrect single-symbol prior. We evaluate the finite-length shaping metric of G\"ultekin, Fehenberger, Alvarado and Willems (\href{https://doi.org/10.3390/e22050581}{\emph{Entropy}, 2020, Eq.~(16)}). In complex-use units it is
\[
 J_k(A)=2\{R_{\rm BMD,axis}(A)-[H(P)-k/648]\}.
\]
The fixed-law BMD integrals and entropy use outward rounding. We invert this monotone diagnostic at 2.5 bits per complex use without fitting a parameter to BLER. The enclosure certifies the diagnostic's threshold, not the peak SNR a particular decoder requires. \(H(P)-k/648\) includes both finite-type loss and deliberately unused matcher capacity.

\begin{center}\small\captionof{table}{Finite-matcher diagnostic versus measured changes in the tested BLER threshold.}
\begin{tabular}{lrr}
\toprule
Intervention & Diagnostic shift (dB) & Observed BLER shift (dB)\\\midrule
Native label, retune law (\(k=810\)) & \(-0.846\) & \(-0.90\)\\
Gray label, retune law (\(k=810\)) & \(-0.503\) & \(-0.45,\ -0.55\)\\
Gray label, transfer 162 bits (reference) & \(+1.513\) & \(+0.10,\ +0.10\)\\
Gray label, transfer 162 bits (retuned) & \(+1.510\) & \(+0.05,\ +0.10\)\\\bottomrule
\end{tabular}
\end{center}
The two observed Gray-label entries are for \(3/4\) and \(5/6\), respectively; the diagnostic does not depend on the parity-check matrix. Native retuning reduces the entropy deficit from 0.14106 to 0.02460 bit per real dimension and moves the diagnostic threshold from 11.033 to 10.187~dB. This reverses the single-use BMD prediction and is close to the observed improvement. Reallocating bits instead lowers \(k/648\) without changing the marginal. The diagnostic then gets the direction right but substantially overstates the magnitude. It ignores the information carried on the newly active systematic signs and their protection by the code. These controls support an implementation-specific interpretation, not a general BLER predictor or a proof that either law optimizes BMD or BLER.

\paragraph*{Independent fixed-SNR replication}
We froze five settings and 16,384 new frames per setting before observing their outcomes. The 810-bit payload, 324 complex uses, native codes, input distributions, labels and decoder match the original arms. The 16-QAM control is the shaped native arm, not a newly selected winner. The five two-sided Clopper--Pearson intervals use Bonferroni adjustment for simultaneous 95\% coverage. They are separate from the original threshold analysis.
\begin{center}\small
\captionof{table}{Fresh frames at fixed peak SNR. The limits are rounded outwards; zero observed errors does not imply zero BLER.}
\begin{tabular}{rlrrr}\toprule
dB & Native arm & Errors & BLER (\%) & Simultaneous 95\% (\%)\\\midrule
12.10 & Shaped 16-QAM & 106 & 0.647 & [0.496, 0.827]\\
12.10 & Retuned 64-QAM & 2549 & 15.558 & [14.835, 16.301]\\
12.60 & Shaped 16-QAM & 0 & 0 & [0, 0.033]\\
12.60 & Retuned 64-QAM & 134 & 0.818 & [0.647, 1.018]\\
12.60 & Reference 64-QAM & 9055 & 55.267 & [54.262, 56.270]\\\bottomrule
\end{tabular}\end{center}
Retuning improves this particular 64-QAM implementation at the same peak. Its 12.60-dB interval still includes 1\%. These fixed settings neither locate a new threshold nor establish an inherent grid penalty.
\section{Minimum number of stored 64-QAM input laws}
For the known-peak comparison, one table entry is one distribution on a normalized grid. The selector may use any entry at any amplitude; the converse does not require consecutive decision regions. Interpolating two entries to synthesize a new distribution is a different model. All losses below are in bits per complex use and refer to symbol mutual information, not BMD, capacity, or a coded error probability.

\paragraph*{A two-state converse}
Write \(R(t)=2\max\{S_2(t),S_4(t),S_8(t)\}\) for the shaped menu at amplitude \(t\). For a single-axis sign-symmetric law \(p\), write \(I_t(p)\) in nats and \(\Delta_t(p)=R(t)-2I_t(p)/\ln 2\). It is enough to exclude a common such \(p\), even if a row is allowed to be any fixed joint law on the 64 points. Indeed, output entropy subadditivity bounds the joint rate by the sum of the marginal rates. Replace the two input marginals by their average and symmetrize it under sign reversal. Concavity and symmetry give a single \(p\), independent of \(t\), whose doubled rate is at least the original joint rate at every \(t\). Conversely, independent axes attain the doubled rate.

Fix amplitudes \(a,b\), a rational weight \(\alpha\in[0,1]\), and symmetric reference outputs \(Q_a,Q_b\). For each \(t\), let \(\ell_t\) be the single-axis rate in nats of any feasible menu witness, and put \(d_t(j)=D(\mathcal N(tj/7,1)\Vert Q_t)\) for \(j=1,3,5,7\). By the divergence identity, \(I_t(p)\le\sum_j p_jd_t(j)\). Hence, simultaneously for all \(p\),
\[
 \max(\Delta_a(p),\Delta_b(p))\ \ge\
 \frac{2}{\ln 2}\left[\alpha\ell_a+(1-\alpha)\ell_b-
 \max_j\{\alpha d_a(j)+(1-\alpha)d_b(j)\}\right].
\]
Taking two separate maxima would discard the common-row restriction. Admissible witnesses and reference outputs can be proposed by any method: the inequality requires neither an optimizer nor monotonicity with amplitude. In thousandths of normalized amplitude the certified packing is
\[
 1000,\ 1742,\ 1889,\ 2070,\ 2305,\ 2634,\ 3144,\ 3427,\ 3767,\ 4245,\ 5119,\ 5661,\ 6382 .
\]
All \(\binom{13}{2}=78\) pair bounds exceed \(0.0021600584\); the weakest certified pair is \((3.144,3.427)\). Thus no twelve fixed joint laws cover the interval.

\paragraph*{A stronger exclusion for quantized magnitude probabilities}
Now both axes use the same row of four counts \(n_j\ge0\), \(\sum n_j=256\), with equiprobable signs. This is the format of Table~I, not an arbitrary quantized joint law. The fourteen witnesses, again in thousandths, are
\[
 1000,\ 1733,\ 1867,\ 2032,\ 2245,\ 2510,\ 2887,\ 3269,\ 3577,\ 3889,\ 4307,\ 5132,\ 5640,\ 6298 .
\]
For a reference output, round each \(2(\ell_t-d_t(j))/\ln 2\) down to integer ticks of \(10^{-12}\) bit per complex use. Their count-weighted average is a lower bound on the deficit of that row. For each amplitude remove a row only when this lower bound exceeds \(0.002005\), retaining a superset of possible rows. Enumerate all \(\binom{259}{3}=2{,}862{,}209\) compositions. Across all 91 pairs, 671 pair--row incidences survive screening at both amplitudes. Directly enclosing the rate of each surviving row excludes it at one endpoint at the same threshold. The true feasible sets are therefore pairwise disjoint at budget \(0.002\).

\paragraph*{Matching constructions}
Table~\ref{tab:minrows} gives the rows in full. At both endpoints of each cell, use a dual upper bound for optimized 4- and 8-PAM (8-PAM includes the binary peaks) and the achievable rate of the \emph{same} row. For \([l,r]\) in squared amplitude, add \((r-l)^2/16\) nat per axis to the larger endpoint difference, then multiply by \(2/\ln 2\). The 14-row and 13-row covers have respectively 927 and 918 closed cells; the maximum outward-rounded upper bounds are \(0.001949086230\) and \(0.001997957174\). Both neighboring rows qualify at a shared endpoint. These schedules attain the two converse bounds at known peaks. These nominal tables were not used for the bounded-error construction in Table~I of the main paper.

\begin{center}\small
\begin{minipage}{\linewidth}\centering
\captionof{table}{Minimum-size nominal schedules. Each row covers from the preceding endpoint (initially 1) through \(T\). Counts are ordered by increasing axis magnitude; each sign is equiprobable.}\label{tab:minrows}
\begin{tabular}{r l r l}\toprule
\multicolumn{2}{c}{Denominator 256} & \multicolumn{2}{c}{Denominator 512}\\
\(T\)&Magnitude counts&\(T\)&Magnitude counts\\\midrule
1.731 & \((0,0,0,256)\) & 1.735 & \((1,0,0,511)\)\\
1.864 & \((16,0,0,240)\) & 1.870 & \((33,0,0,479)\)\\
2.017 & \((30,0,0,226)\) & 2.037 & \((63,0,0,449)\)\\
2.206 & \((43,0,0,213)\) & 2.243 & \((90,0,0,422)\)\\
2.454 & \((55,0,0,201)\) & 2.522 & \((115,0,0,397)\)\\
2.800 & \((66,0,0,190)\) & 2.931 & \((138,0,0,374)\)\\
3.231 & \((76,0,0,180)\) & 3.283 & \((152,6,0,354)\)\\
3.521 & \((64,26,0,166)\) & 3.595 & \((121,64,0,327)\)\\
3.825 & \((51,51,0,154)\) & 3.924 & \((100,110,0,302)\)\\
4.228 & \((48,61,0,147)\) & 4.360 & \((92,130,0,290)\)\\
5.037 & \((44,76,0,136)\) & 5.184 & \((86,158,0,268)\)\\
5.512 & \((46,78,8,124)\) & 5.715 & \((96,148,29,239)\)\\
6.116 & \((51,67,26,112)\) & 6.400 & \((104,133,61,214)\)\\
6.400 & \((53,66,34,103)\) & --- & ---\\
\bottomrule\end{tabular}\end{minipage}
\end{center}

\paragraph*{Minimum size with bounded lookup error}
The observation \(\hat A>0\) affects the lookup only. For \(A\in[1,6.4]\), clip \(\hat A\) to this interval. Clipping cannot enlarge \(|\log(\hat A/A)|\). Set \(\gamma=10^{0.02795/20}\). If the clipped estimate selects a row on \([a,b]\), then the true amplitude belongs to
\[
 [1,6.4]\ \cap\ [a/\gamma,b\gamma]
 \ \subseteq\ [1,6.4]\ \cap\ [a/G,bG],\qquad G=1.003224>\gamma.
\]
This also covers estimates outside the range before clipping. Both closed intervals incident at a switch are tested, so either tie rule is valid. At each endpoint \(x\) of a true-amplitude cell take \(U(x)\), the larger dual upper bound in nats per axis on 4- and 8-PAM. Let \(I_x(p)\) denote the rate of the fixed row. Its complex loss everywhere on a true-amplitude cell \([l,r]\) is at most
\[
 \frac{2}{\ln2}\left(\max_{x\in\{l,r\}}\{U(x)-I_x(p)\}
              +\frac{(r^2-l^2)^2}{16}\right).
\]
For bounded-error lookup, Table~I of the main paper specifies counts and report thresholds; each row must cover the enlarged interval of possible true amplitudes. A floating minimax search proposed counts and switches; acceptance uses rational rows, the strict inequality \(G>\gamma\) in interval arithmetic, and a continuous cell cover. Across the 14 true-amplitude intervals, 965 closed cells and 925 distinct endpoint reference pairs give a maximum upper bound of \(0.001986445795\). Exact true-amplitude endpoints, row labels, and unrounded integer upper bounds are in the verification package. No loss monotonicity at or between switches is assumed.

For example, a true amplitude of \(1.735\) reported as \(1.730\) incurs about \(0.02507\) dB of error. The nominal 14-row schedule selects its corner-only row and loses more than \(0.002182826\) bit per complex use: a feasible 8-PAM witness suffices for this lower bound. Table~I instead selects its second row, for which the cell upper bound is \(0.001293364\).

\paragraph*{Why estimation error rules out thirteen arbitrary joint laws}
A fixed row selected at report \(h\) must meet the budget at every \(t\in[1,6.4]\cap[h/\gamma,h\gamma]\). In thousandths, take the reports
1000, 1734, 1862, 2017, 2211, 2470, 2845, 3252, 3534, 3830, 4236, 5038, 5503, and 6099.
For each of the 91 unordered report pairs select two compatible true amplitudes \(a,b\), one per report. They may depend on the pair: a shared row would have to pass \emph{every} compatible state of both reports. Apply the two-state converse above to that common row. Equivalently, take \(Q_t\otimes Q_t\) as an auxiliary output for the complex channel: its conditional divergence at a grid point is the sum of the two axis divergences. The maximum of their weighted sum over that same grid point at both states is twice the one-axis maximum. This choice of reference puts no independence, symmetry, or quantization restriction on the joint input.
 
Across the 91 pairs the smallest certified lower bound on the larger of the two losses is \(0.002010866178\) bit per complex use. It occurs for reports \(2.211,2.470\) with true amplitudes \(2.204,2.477\), respectively. Thus no two of these reports can select the same law; this does not assume threshold selection, contiguous decision regions, or a particular ordering of rows. Conversely the 14-row product table already covers every admissible report. Its construction is therefore cardinality-optimal even among arbitrary joint laws. The unequal-peak extension is a sufficiency statement only.

\paragraph*{Why the counts persist as the budget changes}
At budget \(0.001998\), the 13-row known-peak table has upper bound \(0.001997957174\); the robust 14-row table has upper bound \(0.001986445795\) and also works at exact peaks. At budget \(0.002005\), all 78 unrestricted known-peak pair bounds, all quantized pair exclusions, and all 91 unrestricted report-pair bounds still exclude sharing. Feasibility is monotone in the budget, so all four minima persist on the closed interval. We do not identify maximal budget endpoints or maximal error tolerance. At known peaks, separate tables with 10, 7, 5 and 3 rows suffice at budgets of 0.004, 0.01, 0.02 and 0.05, respectively; these are not minimum-size claims.

\paragraph*{Which calculations constitute the proof?}
Floating-point searches propose amplitudes, nonnegative counts, dual weights, and switch points. The replay reads rational witnesses, uses the scalar strip and tail bounds of the main text with \(B=6.4,d=1/5\), mesh \(1/32\) and cutoff 22, and recomputes every acceptance inequality in ball or integer arithmetic. The separate Gauss--Hermite midpoint checks are numerical diagnostics only.

\paragraph*{Larger errors}
Let \(M(s)\) be the best shaped three-mode rate and \(I_P(s)\) the rate of a fixed row, with \(s=A^2\). For either rate the increase from \(s_l\) to \(s_h\) lies in \([0,\log_2((1+s_h)/(1+s_l))]\) bits per complex use: integrate I--MMSE with the linear-estimator bound \(\mathrm{mmse}(s)\le 1/(1+s)\) on each axis, then take the maximum for the menu. The change in \(M-I_P\) is bounded in absolute value by the same increment, not twice that increment.

For the row selected by a clipped report, project the true peak SNR (in dB) onto the interval within \(0.02795\) dB of that report. The projected amplitude is between the true amplitude and the report, lies in \([1,6.4]\), and is covered by the same row's certificate. At a report error of at most \(0.25\) dB, the projection moves the true SNR by at most \(0.22205\) dB. Set \(S=4.228^2\) and \(k=10^{0.22205/10}\). For \(A\in[1,4.228]\), the smaller squared amplitude is at most \(S\) and the ratio is at most \(k\). Thus the added deficit is at most \(\log_2((1+kS)/(1+S))<0.069948803\). Independent errors on the two axes contribute at most half this bound each. The shaped menu dominates the uniform menu, which exceeds uniform 64-QAM by at least \(0.2\) bit per complex use here. Subtracting the certified deficit \(0.001986445795\) and the added deficit leaves a gain greater than \(0.12806\) bit per complex use over uniform 64-QAM. This does not extend the \(0.002\)-bit shaped-menu budget to \(0.25\) dB.
\clearpage
\section{Coded lookup with simulated peak-SNR errors}
At a net rate of 2.5 bits per complex use, we compared retaining the 14-row 64-QAM table with a coded selector that could also use uniform 16-QAM. QPSK cannot carry this payload. The selector used the reported peak SNR and a policy frozen after independent training; it was not the optimal three-mode symbol mutual information benchmark of Theorem~3. Each pair of frames shared the calibration error, the 810 payload bits, and the noise over 324 complex uses. The receiver used the true channel. The net rate excludes calibration and signaling overhead.

\paragraph*{Calibration}
The trace was simulated, not measured. The gain and transmitted peak were known; each noise-power estimate used the sufficient statistic of 8192 independent complex Gaussian noise samples. Of 65,536 independent validation updates, 36,814 exceeded the absolute error tolerance of 0.02795~dB (56.17\%; exact 95\% interval, 55.79--56.55\%). An out-of-tolerance update withdraws the sufficient guarantee; it does not establish a budget violation.

\begin{center}
\captionof{table}{First tested peak SNR with observed BLER at most 1\% (dB). Brackets give simultaneous 95\% intervals within each implementation; excess is retained minus selector.}
\label{tab:codedlookup}
\small
\begin{tabular}{@{}lccc@{}}
\toprule
LDPC implementation & Retained 64-QAM & Coded selector & Excess \\
\midrule
Shared rate-$3/4$ mother & 18.90 [18.85, 18.90] & 11.65 [11.60, 11.65] & 7.25 [7.20, 7.30] \\
Native rate-$2/3$ mothers & 18.90 [18.90, 18.95] & 12.10 [12.05, 12.10] & 6.80 [6.80, 6.90] \\
\bottomrule
\end{tabular}
\end{center}

The shared 1944-bit mother was shortened for 16-QAM; the native 64- and 16-QAM mothers had lengths 1944 and 1296 bits. Within each comparison both arms had the same decoding budget: four demapper passes and at most 165,240 (shared) or 114,048 (native) check-edge updates. Rows unable to carry the net payload counted as failures; none was selected at the reported thresholds. The selector used 16-QAM at both of its thresholds.

Each implementation used 112 tested SNRs, with 427,136 (shared) and 464,256 (native) paired confirmation frames. The intervals invert simultaneous binomial bounds over tested SNRs, arms (including exact lookup), and interim looks; there is no interpolation or monotonicity assumption. For native retained 64-QAM at 18.90~dB, 476 errors in 49,152 frames gave an observed BLER below 1\%, but the simultaneous upper limit first met 1\% at 18.95~dB. Neither retained implementation met the observed target on the 82 tested points in the certified amplitude range. Both 18.90-dB estimates lie outside that range, which ends at 16.12~dB; the implementation holds the last row beyond it. Exact lookup left all four threshold estimates unchanged (estimated minus exact: 0.00~dB, intervals $[-0.05,0.05]$~dB). The 7.25- and 6.80-dB gaps describe these implementations, not an intrinsic cost of the 64-QAM grid.

\paragraph*{Paired frames at 14.50~dB}
In a post hoc check of the native implementation, exact lookup always used row 12. Estimated lookup chose row 13 on 1335 of 4096 frames. Of these switches, 140 occurred \emph{within} the $\pm0.02795$-dB tolerance: row 13 failed on all 140 frames, whereas row 12 failed on three of the same frames (137 additional errors; no reverse discordance). On the other 1645 in-tolerance frames neither the row nor any decoding outcome changed. Thus the certified 0.002-bit loss bound for ideal symbol mutual information and the BLER of this particular matcher, code, and decoder answer different questions.

\paragraph*{Matcher and receiver check}
Rows 12 and 13 use magnitude counts \((45,80,2,129)\) and \((49,73,18,116)\) out of 256. For each of the 256 composition offsets per row, the length-648 matcher can carry all 810 payload bits. Both rows use axis labels \((0,1,2,3,6,7,4,5)\) in increasing coordinate order. Independent reconstruction with each row's own prior agrees with all 4097 quantized receiver bins for all eight decoder inputs. Replaying the 140 paired frames reproduces every recorded outcome.

At this SNR, numerical integration gives ideal BMD rates of \(3.5521\) and \(3.4446\) bits per complex use, respectively. Subtracting the finite-matcher penalty \(2[H(P_{\rm mag})-810/648]\) as in Sec.~S6 gives diagnostic values \(3.0157\) and \(2.4256\), on opposite sides of the net rate \(2.5\). The diagnostic suggests why a row switch matters for this implementation; it neither predicts a BLER nor establishes the cause of the measured difference.
\end{document}